 \documentclass[final,5p,times,twocolumn,authoryear]{elsarticle}

\usepackage{amssymb}
\usepackage{lipsum}
\usepackage{url}
\usepackage{amsmath}
\usepackage{booktabs}

\journal{New Astronomy}

\begin{document}

\begin{frontmatter}



\title{Joint Orbital Modeling of Compact Object Candidates in Long-Period Binaries with LAMOST and Gaia DR4}


            
\author[1,2,3]{Chao Xu}

\affiliation[1]{
    organization={Yunnan Observatories, Chinese Academy of Sciences},
    city={Kunming},
    citysep={},
    postcode={650216},
    country={China}
}

\affiliation[2]{
    organization={University of Chinese Academy of Sciences},
    addressline={No.~1 Yanqihu East Rd., Huairou District},
    city={Beijing},
    citysep={},
    postcode={101408},
    country={China}
}

\affiliation[3]{
    organization={Key Laboratory of the Structure and Evolution of
                  Celestial Objects, Chinese Academy of Sciences},
    city={Kunming},
    citysep={},
    postcode={650216},
    country={China}
}

\author[1,3]{Fang-Bin Meng}

\author[1,2,3]{Ping Li}

\author[1,2,3]{Li-Ying Zhu\corref{cor1}}
\ead{zhuly@ynao.ac.cn}
\cortext[cor1]{Corresponding author}


\begin{abstract}

Optical spectroscopic surveys can identify single-lined binaries that may host dormant compact objects.
However, radial velocities (RVs) alone cannot break the degeneracy between companion mass and orbital inclination.
We revisit 74 previously identified candidates by jointly modeling \textit{Gaia} DR4 epoch astrometry and multi-epoch RVs from the LAMOST DR13 Medium-Resolution Survey.
We obtain 62 joint orbital solutions, 47 of which pass our quality cuts.
For 14 of these 47 systems, we found no astrometric orbit in the \textit{Gaia} DR4 non-single-star catalogue.
For the remaining 33, comparison with the catalogue yields a median absolute fractional difference of $0.12\%$ in orbital period and a median absolute difference of $0.55^\circ$ in inclination.
Across the 47 systems, dynamical companion masses range from $0.47$ to $3.64\,M_\odot$, with a median of $0.76\,M_\odot$.
Nine best-fit companion masses exceed the Chandrasekhar limit ($1.44\,M_\odot$).
In six systems, the \textit{Gaia} $G$-band flux fraction inferred from the photocentric and spectroscopic orbits is lower than expected for a single main-sequence companion of the same mass.
%
%
Only J061923 meets both criteria, with a companion mass of approximately $2.47\,M_\odot$ and a median $G$-band flux fraction of $4.01\%$.
The possible far-ultraviolet excess in J084437 supports the case for a white dwarf companion.
For J132900, independent fits to the RVs and \textit{Gaia} astrometry each recover periods of approximately $45.6$ and $1130$~d, suggesting a hierarchical triple.

\end{abstract}




\end{frontmatter}




\section{Introduction}
\label{introduction}


The masses and orbits of white dwarfs, neutron stars, and stellar-mass black holes in binaries constrain models of binary evolution and compact-object formation \citep{2014LRR....17....3P,2024NewAR..9801694E}.
In detached binaries, non-accreting compact objects may be too faint to detect directly.
The orbital motion of the visible star can reveal an unseen companion and constrain its mass \citep{2023MNRAS.521.4323E,2023MNRAS.518.1057E}.

Large-scale spectroscopic surveys, time-domain photometry, and high-precision astrometry have revealed many binaries that may host non-accreting compact objects.
In short-period binaries, tidally induced ellipsoidal variations and radial velocity (RV) measurements can jointly constrain the orbital inclination and companion mass \citep{2021MNRAS.507..104R,2021MNRAS.504.2115G,2023A&A...674A..19G}.
In long-period single-lined spectroscopic binaries (SB1s), where ellipsoidal variations are generally weak, RV measurements can help identify compact-object candidates \citep{2024ApJ...969..114L,2024MNRAS.532.1718Q,2026ApJ..1004...83L}.
For a given primary mass, however, the spectroscopic mass function yields only a lower limit on the companion mass if the orbital inclination is unknown.
Astrometry can constrain the inclination and thus help determine the dynamical mass of the companion.

\textit{Gaia} enables large-scale studies of binary stars through precise measurements of stellar positions, parallaxes, proper motions, and RVs \citep{2016A&A...595A...1G,2021MNRAS.506.2269E}.
For unresolved binaries, the projected orbit of the photocentre provides an independent constraint on the orbital inclination \citep{2023A&A...674A..34G}.
\textit{Gaia} Data Release 4 \footnote{\url{https://gea.esac.esa.int/archive/}} covers approximately 66 months of observations \citep{2026arXiv261206191G,2026arXiv261202792F}.
Its non-single-star catalogue includes more than 3.6 million astrometric orbital solutions \citep{2026arXiv261204623A}.
The epoch astrometry and RVs in DR4 also allow independent orbital fits, even for binaries without a catalogued astrometric orbit \citep{2026arXiv261203167H,2026arXiv261204042B,2026arXiv261207386D}.

However, \textit{Gaia} astrometry alone may not adequately constrain binary orbits when the photocentric signal is weak or the orbital phase coverage is insufficient.
In such cases, multi-epoch ground-based RV measurements can provide independent constraints on the orbital period and determine the RV semi-amplitude of the visible star.
The Large Sky Area Multi-Object Fiber Spectroscopic Telescope (LAMOST) provides such measurements \citep{2012RAA....12.1197C,2012RAA....12..723Z,2015RAA....15.1095L,2022Innov...300224Y}.
Its Medium-Resolution Survey obtains multi-epoch spectra at a resolving power of $R\sim7500$ \citep{2020ApJS..251...15Z,2021ApJS..256...14Z}.

\textit{Gaia} DR4 has enabled systematic searches for compact companions \citep{2026arXiv261209075Z,2026arXiv261210109J} and studies of their mass distribution \citep{2026arXiv261215148S}.
Joint fits to \textit{Gaia} epoch astrometry and RVs have refined companion mass estimates \citep{2026arXiv261213669J,2026arXiv261206390W}.
Independent RV measurements have also helped reassess previously reported black hole candidates \citep{2026arXiv261209854Q,2026arXiv261209953A}.
Before the release of \textit{Gaia} DR4, \citet{2026ApJ..1004...83L} used LAMOST DR12 low- and medium-resolution spectra obtained at multiple epochs to identify 74 long-period SB1s that may host compact objects.

In this work, we revisit this sample by jointly modeling Gaia DR4 epoch astrometry and multi-epoch RV measurements to constrain companion masses and assess their nature.
Sections~2 and~3 describe the sample selection, observational data, and orbital modeling.
Section~4 presents the orbital solutions, Section~5 discusses their physical implications
Finally, Section 6 summarizes the main findings and conclusions.


\section{Sample Selection and Observational Data}
\label{sec2}

\subsection{Sample Selection}
Our parent sample comprises the 74 long-period SB1s identified by \citet{2026ApJ..1004...83L}.
We cross-match the parent sample with the Gaia DR4 non-single-star (NSS) catalogue and classify the systems into three groups according to their available orbital solutions.
Group A comprises 25 systems with astrometric orbital solutions but no combined astrometric--spectroscopic solutions;
Group B comprises 20 systems with combined astrometric--spectroscopic orbital solutions;
and Group C comprises 29 systems for which no astrometric orbital solutions were retrieved.
%

\subsection{Gaia DR4 Astrometry}

We retrieve epoch astrometry for the candidate binaries from \textit{Gaia} DR4 (\texttt{epoch\_astrometry}).
Our orbital fits use the along-scan (AL) measurements, which are more precise than their across-scan (AC) counterparts \citep{2026arXiv261203167H}.
For an unresolved binary, these measurements at different epochs and scan angles constrain the projected orbit of the photocentre.
For each CCD observation, we extract the AL local plane coordinate $w$ (\texttt{centroid\_pos\_al}) and its formal uncertainty $\sigma_w$ (\texttt{centroid\_pos\_error\_al}).
We also extract the observation time $t_{\rm obs}$ (\texttt{obs\_time\_tcb}), the scan position angle $\theta$ (\texttt{scan\_pos\_angle}), and the AL parallax factor $f_w$ (\texttt{parallax\_factor\_al}).
The source-specific parallax bias $Z$ (\texttt{tentative\_parallax\_bias}) from the \textit{Gaia} DR4 \texttt{gaia\_source} table is used to correct the parallax when deriving the companion flux fractions (Section~3.3).

We retain only field-of-view transits with at least five valid measurements from the astrometric field CCDs.
Within each transit, we average the AL coordinates using inverse-variance weights $1/\sigma_w^2$ to obtain a single AL position for the orbital fit (Section~3).
We use the same weights to average the barycentrically corrected times and parallax factors and to compute the circular mean of the scan angles.
%

\subsection{LAMOST Radial Velocities}

We adopt the multi-epoch radial velocities (RVs) from the LAMOST DR13 Medium-Resolution Survey (MRS) catalogue.
The MRS spectra have a resolving power of $R\sim7500$ and cover 4950--5350\,\AA{} and 6300--6800\,\AA{} in the blue and red arms, respectively.
%
For the main joint orbital fits, we use only RVs from the MRS to ensure data homogeneity and minimize systematic offsets between surveys.
%

%
The MRS pipeline measures RVs by cross-correlation with synthetic Kurucz templates and calibrates the velocity zero point using RV standard stars \citep{2019ApJS..244...27W}.
\citet{2026ApJ..1004...83L} examined the multi-epoch spectra and found no detectable spectral signatures of luminous companions.
%
For the combined blue- and red-arm spectra, we adopt the zero-point-corrected RVs $v$ (\texttt{rv\_br1}) and their formal uncertainties $\sigma_v$ (\texttt{rv\_br1\_err}).
We retain only coadded spectra (\texttt{coadd} $=1$) with \texttt{rv\_br\_flag} $=0$ and a signal-to-noise ratio $\geq 20$ in at least one arm.
We further require $|v|<700~\mathrm{km\,s^{-1}}$ and $0.001\leq\sigma_v\leq25~\mathrm{km\,s^{-1}}$.
After removing duplicate entries, we obtain 1653 RV measurements for the 74 systems.

Compared with DR12, DR13 adds 65 RV measurements and extends the time baselines for 31 systems.
For the eight pairs of same-night observations, the expected orbital RV changes are small compared with the measurement uncertainties.
We therefore average the RVs and observation times of each pair using inverse-variance weights $1/\sigma_v^2$, yielding 1645 nightly RVs.




\section{Orbital Modeling}

\subsection{Astrometric and Radial Velocity Models}

%
For an unresolved binary, the apparent motion of the photocentre combines proper motion, annual parallax, and orbital motion.
We model the AL coordinate at the $j$-th transit as
\begin{equation}
    w_j^{\rm model} = w_{{\rm 5p},j} + w_{{\rm orb},j},
    \label{eq:1}
\end{equation}
where $w_{{\rm 5p},j}$ and $w_{{\rm orb},j}$ denote the five-parameter astrometric and orbital contributions, respectively.
%

%
Assuming constant proper motion of the system barycentre, we express the five-parameter astrometric term as
\begin{equation}
\begin{aligned}
    w_{{\rm 5p},j} =&{}
    (\Delta\alpha_0^* + \mu_{\alpha^*}\tau_j)
    \sin\theta_j \\
    &+ (\Delta\delta_0 + \mu_\delta\tau_j)
    \cos\theta_j \\
    &+ \varpi f_{w,j},
\end{aligned}
\label{eq:2}
\end{equation}
where $\Delta\alpha_0^*=\Delta\alpha_0\cos\delta_0$ and $\Delta\delta_0$ are the position offsets in right ascension and declination, respectively, at the reference epoch $t_{\rm ref}$ (J2017.5).
The corresponding proper motion components are $\mu_{\alpha^*}=\mu_\alpha\cos\delta_0$ and $\mu_\delta$, and the parallax $\varpi$ is a free parameter in the fit.
The parallax zero-point correction is applied only after fitting, when converting the angular semimajor axis of the photocentric orbit to its physical value (Section~3.3).
With $t_j$ and $t_{\rm ref}$ expressed in days, $\tau_j=(t_j-t_{\rm ref})/365.25$ gives the time offset in Julian years.

Following \citet{2023A&A...674A...9H}, we express the orbital contribution to the AL coordinate as
\begin{equation}
    w_{{\rm orb},j} =
    (BX_j+GY_j)\sin\theta_j
    +(AX_j+FY_j)\cos\theta_j,
    \label{eq:4}
\end{equation}
%
where $A$, $B$, $F$, and $G$ are the Thiele--Innes constants \citep{2009ApJS..182..205W}.
These depend on four Campbell elements, namely the angular semimajor axis of the photocentric orbit $a_0$, the inclination $i$, the longitude of the ascending node $\Omega$, and the argument of periastron $\omega$.
The rectangular orbital coordinates $X_j$ and $Y_j$ are given by
\begin{equation}
\begin{aligned}
    X_j &= \cos E_j-e,\\
    Y_j &= \sqrt{1-e^2}\sin E_j,\\
    E_j-e\sin E_j &= \frac{2\pi}{P}(t_j-T_{\rm peri}),
    \label{eq:5}
\end{aligned}
\end{equation}
where $E_j$ is the eccentric anomaly, $P$ is the orbital period, $e$ is the eccentricity, and $T_{\rm peri}$ is the epoch of periastron passage.
%
%

We model the RV of the visible primary at epoch $k$ as
\begin{equation}
    v_k^{\rm model} =
    \gamma + K_1
    \left[\cos(\nu_k+\omega)+e\cos\omega\right],
    \label{eq:6}
\end{equation}
where $\gamma$ is the systemic velocity, $K_1$ is the RV semi-amplitude, and $\nu_k$ is the true anomaly, given by
\begin{equation}
    \tan\frac{\nu_k}{2}
    =
    \sqrt{\frac{1+e}{1-e}}
    \tan\frac{E_k}{2}.
    \label{eq:7}
\end{equation}
%

%
The astrometric and RV models share the orbital elements $(P,e,T_{\rm peri},\omega)$.
We allow $a_0$ and $K_1$ to vary independently in the joint fit because the astrometry traces the photocentre and the RVs trace the visible primary.

\subsection{Joint Orbital Fitting}

For systems with valid LAMOST RVs on at least seven nights, we search for candidate periods.
We use the periods reported by \citet{2026ApJ..1004...83L} as additional starting values and allow $P$ to vary freely in the subsequent Keplerian fits.
For each spectroscopic solution, we estimate the astrometric projection coefficients by weighted least squares and use them to initialize $a_0$, $i$, and $\Omega$ in the joint fit.
%
%
Assuming independent Gaussian errors, we write the joint log-likelihood as
%
\begin{equation}
\begin{aligned}
    \ln\mathcal{L}_{\rm joint}
    ={}& -\frac{1}{2}\sum_{j=1}^{N_{\rm AL}}
    \left[
    \frac{(w_j^{\rm obs}-w_j^{\rm model})^2}
    {\widetilde{\sigma}_{w,j}^{\,2}}
    + \ln(2\pi\widetilde{\sigma}_{w,j}^{\,2})
    \right] \\
    &-\frac{1}{2}\sum_{k=1}^{N_{\rm RV}}
    \left[
    \frac{(v_k^{\rm obs}-v_k^{\rm model})^2}
    {\widetilde{\sigma}_{v,k}^{\,2}}
    + \ln(2\pi\widetilde{\sigma}_{v,k}^{\,2})
    \right],
\end{aligned}
\label{eq:8}
\end{equation}
%
where $N_{\rm AL}$ and $N_{\rm RV}$ are the numbers of valid AL transits and RV observing nights, respectively.
%

To account for excess scatter, we scale the AL uncertainties by $s_{\rm AL}\geq1$ and add an RV jitter term $s_{\rm RV}\geq0$ in quadrature, giving
\begin{equation}
\begin{aligned}
\widetilde{\sigma}_{w,j}
&=s_{\rm AL}\sigma_{w,j}^{\rm input},\\
\widetilde{\sigma}_{v,k}^{\,2}
&=\sigma_{v,k}^{\,2}+s_{\rm RV}^{\,2},
\end{aligned}
\label{eq:9}
\end{equation}
where $\sigma_{w,j}^{\rm input}$ is the AL uncertainty after
preprocessing and $\sigma_{v,k}$ is the formal uncertainty
of the nightly RV.

We fit the orbit in the Campbell parameterization using the trust region reflective (TRF) algorithm.
For each trial orbit, we solve for the five astrometric parameters and the systemic velocity by weighted least squares.
We alternate between fitting the orbit and updating the noise parameters, retaining the solution with the highest joint likelihood.
We estimate uncertainties from local multivariate Gaussian draws, holding the fitted noise parameters fixed and accounting for the conditional covariance of the five astrometric parameters.

For each data set, we compute the normalized root mean square (NRMS) and the maximum absolute normalized residual as
\begin{equation}
\begin{gathered}
    z_n=\frac{y_n^{\rm obs}-y_n^{\rm model}}
    {\sigma_n^{\rm formal}},\\
    \mathrm{NRMS}=\sqrt{\frac{1}{N}\sum_{n=1}^{N}z_n^2},
    \qquad
    Z_{\rm max}=\max_n |z_n|,
\end{gathered}
\label{eq:10}
\end{equation}
where $y_n$ denotes one of the $N$ AL or RV measurements and $\sigma_n^{\rm formal}$ is its formal uncertainty before scaling or adding jitter.

We compute the conditional difference in the Bayesian information criterion,
$\Delta\mathrm{BIC}=\mathrm{BIC}_{\rm null}-\mathrm{BIC}_{\rm orb}$, separately for the AL and RV data.
The null models are a five-parameter astrometric model and a constant velocity, respectively.
If $\Delta\mathrm{BIC}_{\rm AL}<10$, we refit the RVs alone.

For the main sample, we retain only joint solutions based on RVs from at least 12 distinct nights and at least 20 valid AL transits.
Both data sets must satisfy $\mathrm{NRMS}\leq2$, $Z_{\rm max}\leq5$, and $\Delta\mathrm{BIC}>10$.
The RVs must span at least one period, with no phase gap exceeding 0.35 cycles.
The predicted RVs at the observed epochs must cover at least 70\% of the full range $2K_1$.
We exclude solutions near the period search limits or with unresolved period aliases.
Finally, we require
\begin{equation}
\frac{K_{1,84}-K_{1,16}}{2K_{1,\rm best}}\leq0.25,
\label{eq:11}
\end{equation}
where the subscripts 16 and 84 denote percentiles of the sampled $K_1$ distribution and $K_{1,\rm best}$ is the best-fitting RV semi-amplitude.
%

\subsection{Mass Function and Photocentric Orbit}

For a single-lined spectroscopic binary, the spectroscopic mass function is given by \citep{2023MNRAS.521.5927J}
\begin{equation}
    f(M) =
    \frac{PK_1^3(1-e^2)^{3/2}}{2\pi G}
    = \frac{M_2^3\sin^3 i}{(M_1+M_2)^2},
    \label{eq:12}
\end{equation}
where $M_1$ and $M_2$ are the masses of the primary and its companion, respectively, and $G$ is the gravitational constant.
%
%
%
%
We adopt $M_1$ from Table~4 of \citet{2026ApJ..1004...83L} and compute $f(M)$ from the best-fitting values of $P$, $K_1$, and $e$ from each joint orbital solution.
Using the same $f(M)$ and $M_1$, we solve Eq.~(\ref{eq:12}) numerically at $i=90^\circ$ for the minimum companion mass $M_{2,\min}$ and at the best-fitting inclination for $M_2$.
%
We propagate the uncertainties in the orbital parameters and $M_1$ through Monte Carlo sampling, treating $M_1$ as independent of the orbital parameters.
The 16th and 84th percentiles of the resulting mass distributions define the corresponding 68\% uncertainty intervals.

%

We use the \textit{Gaia} photocentric orbit to estimate the companion's contribution to the total $G$-band flux.
The physical semimajor axis of the photocentric orbit is
\begin{equation}
    a_{\rm phot} = \frac{a_0}{\varpi-Z}\,\mathrm{AU},
    \label{eq:13}
\end{equation}
where $a_0$ and $\varpi$ are obtained from the joint fit and $Z$ is the source-specific parallax bias (Section~2.2), all expressed in mas.
Since $a_0$ and $K_1$ are fitted independently, the zero-point correction does not affect the fitted inclination or the dynamical companion mass for a given $M_1$.

We define the companion's mass and $G$-band flux fractions as
\begin{equation}
    \mathcal{B} = \frac{M_2}{M_1+M_2},
    \qquad
    \beta_G = \frac{F_{2,G}}{F_{1,G}+F_{2,G}},
    \label{eq:14}
\end{equation}
where $F_{1,G}$ and $F_{2,G}$ are the $G$-band fluxes of the primary and companion, respectively.
For a relative orbit of semimajor axis $a_{\rm rel}$, the photocentric semimajor axis is
\begin{equation}
    a_{\rm phot}
    = \left|\mathcal{B}-\beta_G\right|a_{\rm rel}.
    \label{eq:15}
\end{equation}
The semimajor axes alone do not determine the sign of $\mathcal{B}-\beta_G$.
For all 47 systems in our main sample, we assume that the photocentre lies on the same side of the barycentre as the visible primary ($\beta_G<\mathcal{B}$).
%
Using Kepler's third law, we can then rewrite Eq.~(2) of \citet{2023A&A...674A..34G} as
\[
    \widehat{\beta}_G
    = \mathcal{B}-\frac{a_{\rm phot}}{a_{\rm rel}}
    = \mathcal{B}\left(1-\frac{a_{\rm phot}}{a_1}\right),
\]
where $a_1$ is the semimajor axis of the primary's orbit about the barycentre,
\[
    a_1 = \mathcal{B}a_{\rm rel}
        = \frac{P K_1\sqrt{1-e^2}}{2\pi\sin i}.
\]

For each system, we compute $\widehat{\beta}_G$ from 3000 paired draws of the orbital parameters and component masses, treating $Z$ as fixed.
%
%
We retain negative estimates ($a_{\rm phot}>a_1$) as diagnostics and report the median and central 68\% interval of the untruncated distribution.
The 2.5th and 97.5th percentiles define the 95\% interval used in Section~5.1.
%



\section{Orbital Solutions}
\subsection{Overview}

We obtain joint orbital solutions for 62 of the 74 systems.
Of these, 47 meet all the quality criteria in Section 3.2 and form our main sample.
The sample includes 18 of the 25 systems in Group A, 15 of the 20 in Group~B, and 14 of the 29 in Group C.
For these Group~C systems, our joint fits constrain the orbital inclinations and companion masses even though we retrieved no astrometric orbits from the \textit{Gaia} DR4 NSS catalogue.

The remaining 15 joint solutions fail at least one quality cut, most often because of poor RV phase coverage or large normalized AL or RV residuals.
We list these solutions for comparison only.
For 11 other systems, the initial single-orbit fits yield no significant photocentric signal.
We therefore fit the RVs alone and obtain usable spectroscopic mass functions for eight of these systems.
The RV-only fits leave the periods of J005516, J050447, and J132900 ambiguous (Section~5.3).

We do not fit an orbit for J063343 because it has valid MRS RVs on only four nights, fewer than the seven required for a Keplerian fit with a free period.
Tables~\ref{tab:1}--\ref{tab:3} list the orbital parameters, companion masses, and $G$-band flux fractions for Groups A--C.
Where available, we include comparison values from \textit{Gaia} DR4 and \citet{2026ApJ..1004...83L}.
Appendix~A shows the photocentric orbits and phase-folded RV curves for all 47 systems in the main sample.

\subsection{Comparison of Orbital Parameters}

\begin{figure}[htbp]
    \centering
    \includegraphics[width=\columnwidth]{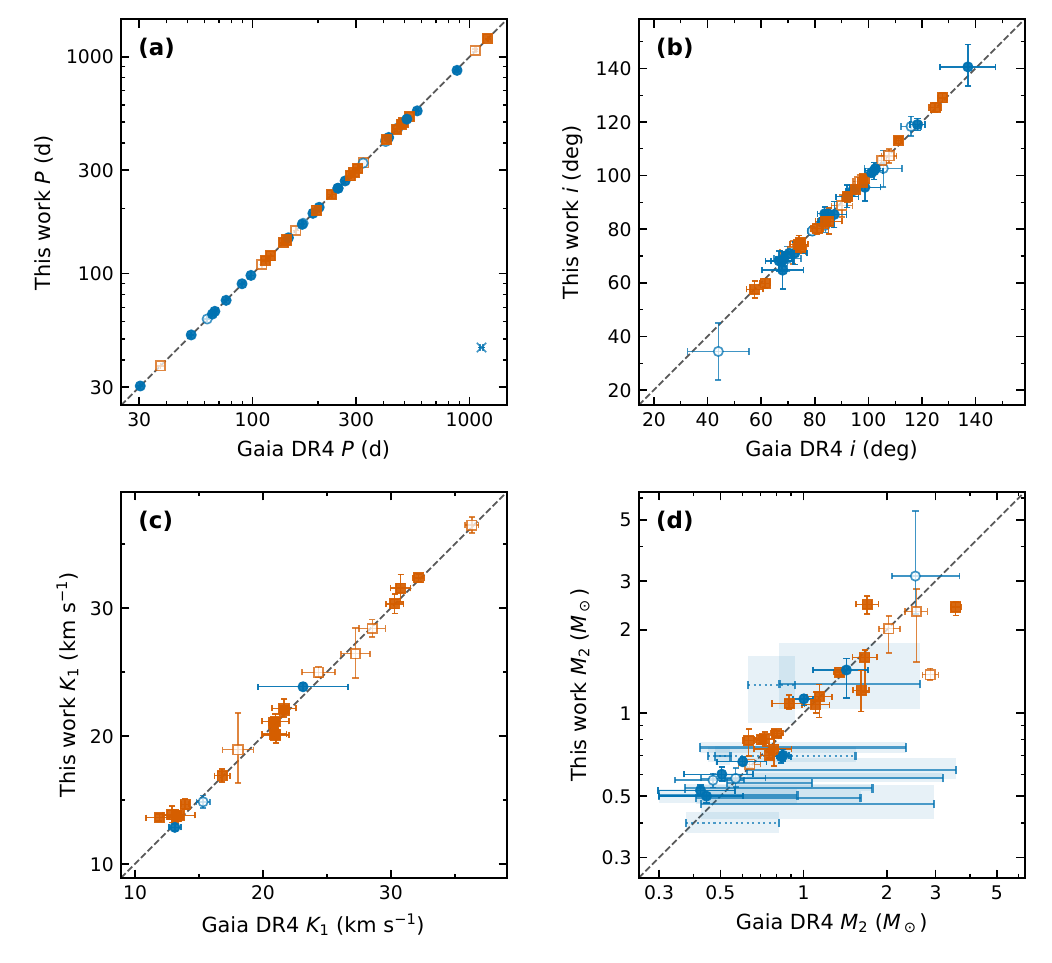}
    \caption{
    Filled and open symbols denote joint orbital solutions that pass and fail the quality criteria in Section3.2, respectively.
    The cross in (a) marks the RV-only period of J132900 (Section 5.3).
    For the three Group~A systems in (c), the catalogue $K_1$ values come from separate \textit{Gaia} SB1 solutions whose periods agree with the astrometric periods to within 5\%.
    In (d), horizontal segments represent the \textit{Gaia} mass ranges for systems without catalogue point estimates.
    Solid and dotted segments indicate accepted and rejected solutions, respectively.
    The vertical extent of each shaded box represents our
    68\% uncertainty interval.
    Dashed diagonals indicate equality.
    }
    \label{fig_2}
\end{figure}

To assess the reliability of our joint orbital solutions, we compare the orbital parameters and companion masses derived for Groups~A and~B with the corresponding values from \textit{Gaia} DR4 (Fig.~\ref{fig_2}).
We restrict the quantitative comparison to the 33 systems that meet the quality criteria in Section~3.2.

%

As shown in Fig.~\ref{fig_2} (a) and (b), our orbital periods and inclinations are generally consistent with those reported in Gaia DR4.
The median absolute fractional difference in $P$ relative to \textit{Gaia} DR4 is 0.12\%, and the median absolute difference in $i$ is $0.55^\circ$ (Fig.~\ref{fig_2} (a,b)).
Of the 23 systems in Fig.~\ref{fig_2} (c), 15 in Group~B and two in Group~A (J084940 and J142728) pass our quality cuts.
For these 17 systems, the median absolute fractional difference in $K_1$ is 2.59\%.

\begin{figure}[htbp]
    \centering
    \includegraphics[width=\columnwidth]{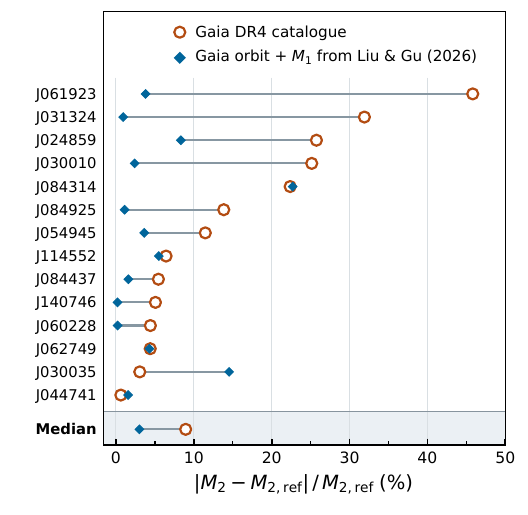}
    \caption{
    Absolute fractional differences in companion mass for 14 Group~B systems.
    $M_2$ is our estimate, and $M_{2,\mathrm{ref}}$ is either the \textit{Gaia} DR4 catalogue mass (open circles) or the mass recalculated from the \textit{Gaia} orbit using our adopted $M_1$ (filled diamonds).
    %
    Lines connect paired values, and the shaded row shows the median absolute fractional difference for each choice of $M_{2,\mathrm{ref}}$.
    }
    \label{fig_3}
\end{figure}

\textit{Gaia} DR4 provides point estimates of $M_2$ for 22 of the 33 systems (Fig.~\ref{fig_2} (d)).
For these systems, the median absolute fractional difference in $M_2$ is 12.35\%.
To assess the effect of the adopted primary mass, we recalculate $M_2$ for the 14 Group~B systems in this subset using $P$, $e$, $K_1$, and $i$ from the combined \textit{Gaia}
solutions and the primary masses adopted here \citep{2026ApJ..1004...83L}.
For this subset, the median absolute fractional difference falls from 8.96\% to 3.01\%, with smaller discrepancies in 11 of the 14 systems (Fig.~\ref{fig_3}).
The two largest remaining discrepancies, 22.69\% for J084314 and 14.53\% for J030035, arise mainly from differences in $K_1$.
The agreement in $P$ and $i$ supports applying the same fitting procedure to Group C.

\subsection{Companion Masses and Flux Fractions}

\begin{figure*}[htbp]
    \centering
    \includegraphics[width=\textwidth]{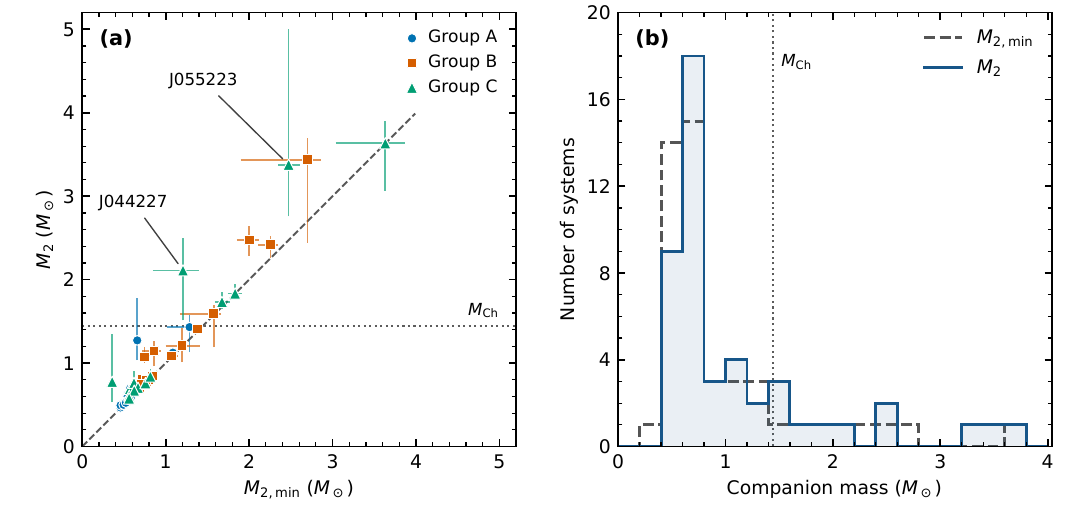}
    \caption{
    Dynamical and minimum companion masses for the 47 systems in the main sample.
    (a) For each system, we use the same $f(M)$ and $M_1$ to derive $M_2$ at the fitted inclination and $M_{2,\min}$ at $i=90^\circ$ (Section~3.3).
    The dashed line indicates equality, and the error bars span the 16th--84th percentiles.
    (b) Distributions of $M_{2,\min}$ (dashed grey line) and $M_2$ (solid blue line) in bins of $0.2\,M_\odot$.
    Dotted lines mark the Chandrasekhar limit ($1.44\,M_\odot$) in both panels.
    }
    \label{fig_4}
\end{figure*}

The best-fit companion masses $M_2$ in our main sample range from $0.47$ to $3.64\,M_\odot$, with a median of $0.76\,M_\odot$.
Of the 47 companions, 30 have masses below $1.0\,M_\odot$.
In 32 of the 47 systems, $M_2$ exceeds the minimum companion mass $M_{2,\min}$ by less than 10\% (Fig.~\ref{fig_4} a).
The distributions of $M_{2,\min}$ and $M_2$ both peak in the $0.6$--$0.8\,M_\odot$ bin (Fig.~\ref{fig_4} b).
%
%
For orbits far from edge-on, however, the two mass estimates can differ substantially.
In Group~C, for example, using the fitted inclinations raises the inferred mass from $1.21$ to $2.11\,M_\odot$ for J044227 and from $2.47$ to $3.38\,M_\odot$ for J055223.
Nine systems have best-fit companion masses above $M_{\rm Ch}=1.44\,M_\odot$, the adopted Chandrasekhar limit for non-rotating white dwarfs \citep{1935MNRAS..95..207C}.
In eight of these systems, the entire 68\% interval for $M_2$ lies above this limit.
Of the nine, only J044227 has $M_{2,\min}<M_{\rm Ch}$.

\begin{figure*}[htbp]
    \centering
    \includegraphics[width=\textwidth]{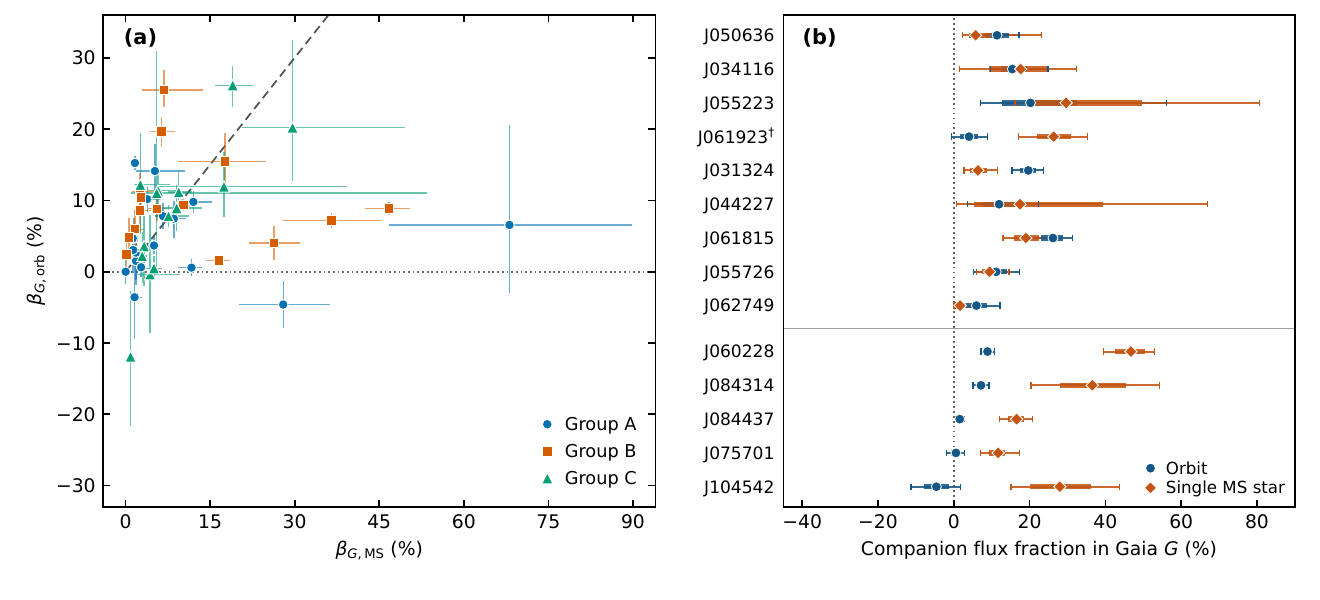}
    \caption{
    Companion flux fractions in the \textit{Gaia} $G$ band.
    (a) Orbit-based estimates using zero-point-corrected parallaxes versus single MS predictions for all 47 systems.
    Symbols and error bars show medians and central 68\% intervals.
    The dashed line marks equality.
    (b) The nine systems above the horizontal line have best-fit $M_2>M_{\rm Ch}$.
    J061923$^{\dagger}$ and the five systems below the line show a flux deficit based on the 95\% intervals.
    Thick and thin bars show the 68\% and 95\% intervals, respectively.
    Dotted lines mark $\beta_G=0$ in both panels.
    }
    \label{fig_6}
\end{figure*}

To further constrain the nature of the companions, we examine their contributions to the total \textit{Gaia} $G$-band flux.
When a companion contributes little light, the photocentric semimajor axis $a_{\rm phot}$ is nearly equal to the semimajor axis of the primary's orbit $a_1$.
Small uncertainties in either quantity can then yield $a_{\rm phot}>a_1$, resulting in negative estimates of $\beta_G$.

The 68\% uncertainty interval for $\beta_G$ includes zero in 13 of the 47 systems.
Among the nine systems with best-fit companion masses above $M_{\rm Ch}$, none has a 68\% interval that includes zero.
Only J061923 is consistent with zero at the 95\% level, with $\beta_G=4.01^{+2.36}_{-2.43}\%$ (68\% interval).

%




\section{Discussion}

\subsection{Mass--Luminosity Constraints}

To test the main-sequence (MS) companion hypothesis, we compare the \textit{Gaia} $G$-band flux fraction $\beta_G$ inferred from the orbit with that expected for a single MS star of mass $M_2$.
Because some primaries have evolved off the MS, we derive their absolute $G$-band magnitudes $M_{G,1}$ from the radii and effective temperatures reported by \citet{2026ApJ..1004...83L} and the bolometric corrections of \citet{2018A&A...616A...8A}.
For the companion, we obtain $M_{G,2}^{\rm MS}$ from the updated dwarf sequence of \citet{2013ApJS..208....9P} for $M_2<1.4\,M_\odot$ and the mass--luminosity relation of \citet{2022Ap&SS.367...37M} for $M_2\geq1.4\,M_\odot$.
The predicted companion flux fraction is

%
%
\begin{equation}
    \beta_{G,\rm MS}
    =
    \frac{1}{1+10^{0.4(M_{G,2}^{\rm MS}-M_{G,1})}},
    \label{eq:beta_ms}
\end{equation}
Monte Carlo sampling propagates uncertainties in $M_2$ and in the primary's radius and effective temperature.

Figure~\ref{fig_6} (a) shows the median flux fractions and central 68\% intervals for all 47 systems.
We use the central 95\% intervals to identify flux excesses and deficits.
J031324, J142728, and J114552 show an apparent flux excess, with the lower bound on $\beta_G$ exceeding the upper bound on $\beta_{G,\rm MS}$.
%
%
%
%
%

We identify a flux deficit when the upper bound of the 95\% interval for $\beta_G$ is non-negative and lies below the lower bound of the corresponding interval for $\beta_{G,\rm MS}$.
%
%
Figure~\ref{fig_6} (b) shows all six systems that meet this criterion together with the nine systems whose best-fit companion masses exceed $M_{\rm Ch}$.
Only J061923 meets both criteria.
Its companion mass is $2.475^{+0.170}_{-0.189}\,M_\odot$, yet its inferred $G$-band flux fraction of $4.01^{+2.36}_{-2.43}\%$ is substantially lower than the $26.36^{+4.50}_{-4.45}\%$ expected for a single MS star of the same mass.

Although combining photocentric and spectroscopic orbits constrains the companion's flux contribution, the inferred flux fractions are sensitive to systematic errors in the astrometry and RVs \citep{2026OJAp....972274E}.
The identification of flux deficits also depends on the adopted primary masses and the mass--luminosity relation.
For J061923, adopting the \textit{Gaia} primary mass of $1.25\,M_\odot$ instead of $2.52\,M_\odot$ leads to overlapping 95\% intervals.
A flux deficit disfavors a single MS companion of the inferred mass, but an unresolved inner binary may also account for the observed deficit \citep{2023MNRAS.518.2991S}.

\subsection{Search for Ultraviolet Excess}

%

Four of the six systems with a $G$-band flux deficit (Section~5.1) have usable GALEX photometry.
We fit the optical and infrared spectral energy distributions (SEDs) of the primaries using ATLAS9 \citep{2003IAUS..210P.A20C}, BT-Settl \citep{2011ASPC..448...91A}, PHOENIX \citep{2013A&A...553A...6H}, and the spectral library of \citet{2014MNRAS.440.1027C}.
For each system, we fix the atmospheric parameters to the LAMOST DR7 values and adopt the distance inferred from the zero-point-corrected parallax (Section~3.3).
The primary radius and extinction are common to all four models.
We exclude the GALEX measurements from the fits to test for ultraviolet (UV) excess.
None of the three systems with only near-UV photometry (J084314, J075701, and J104542) shows an excess in all four models.

For J084437, a member of NGC~2632, all four models predict far-UV (FUV) flux densities of $2.11$--$4.56\,\mu$Jy, well below the observed $13.62\pm1.05\,\mu$Jy.
This FUV excess is consistent with the findings of \citet{2025ApJ...982...20I}, who inferred a white dwarf temperature of $11100\pm100$~K for this system (their candidate~53) using the same GALEX FUV measurement.
Together with the dynamical companion mass of $0.844_{-0.020}^{+0.019}\,M_\odot$ and the low $G$-band flux fraction of $1.57_{-0.56}^{+0.55}\%$, the FUV excess supports the presence of a white dwarf companion.



\subsection{Orbital Period Discrepancies}

Among the 73 systems with RV-based orbital solutions (Section 4.1), J005516 and J050447 show competing periods near 178 and 356 d in the LAMOST RVs, possibly owing to seasonal sampling.
The longer-period solutions fail to reproduce the \textit{Gaia} DR4 RVs.
The combined LAMOST and \textit{Gaia} RVs favour periods of 177.975 d for J005516 and 177.492 d for J050447.
At these periods, neither system meets the astrometric detection criteria in Section 3.2, leaving both inclinations poorly constrained.

\begin{figure}[!htbp]
    \centering
    \includegraphics[width=\columnwidth]{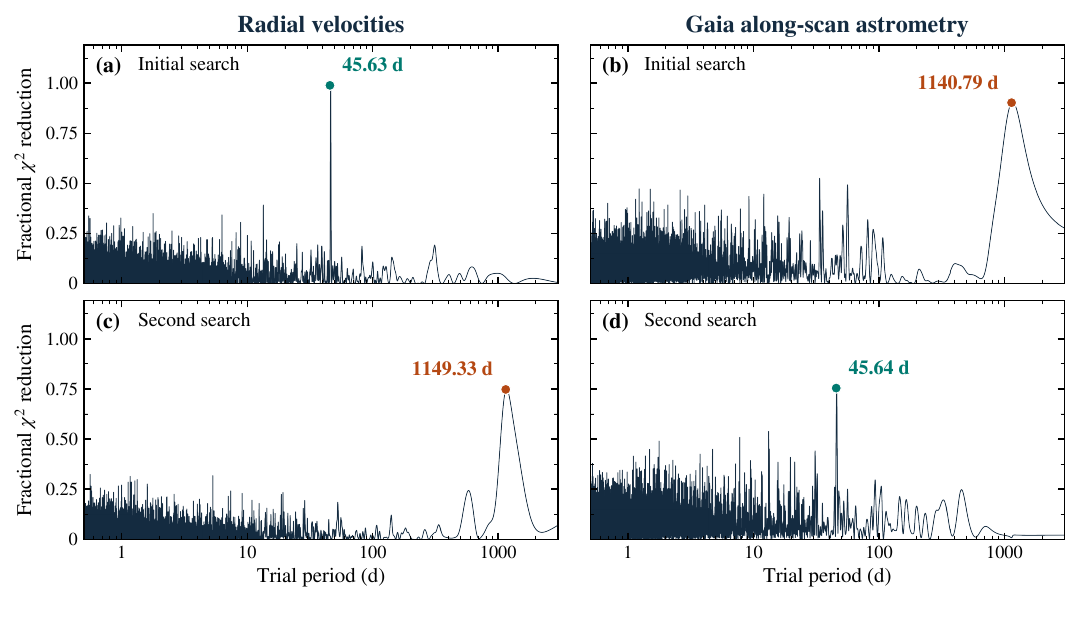}
    \caption{
    Periodograms of the combined RVs (left) and \textit{Gaia} AL astrometry (right) of J132900.
    The top row shows the initial searches and the bottom row shows the searches after including the dominant Keplerian orbit in each baseline model.
    Filled circles mark the highest peak in each panel.
    }
    \label{fig_9}
\end{figure}

For J132900, the combined RVs show a dominant period of 45.63 d, consistent with \citet{2026ApJ..1004...83L}.
The periodogram of the \textit{Gaia} along-scan (AL) astrometry peaks at 1140.79 d, close to the DR4 catalogue period of 1136.55 d.
To test for both signals in each data set, we perform independent weighted least-squares period searches over 0.5--3000 d (Fig.~\ref{fig_9}).
The initial RV model includes a zero point for each instrument, while the AL model uses the five astrometric parameters of Section~3.1.
At each trial period $P$, we add a circular orbit and define the periodogram power as
\begin{equation}
    \mathcal{P}(P)=\frac{\chi_0^2-\chi^2(P)}{\chi_0^2},
    \label{eq:17}
\end{equation}
where $\chi_0^2$ and $\chi^2(P)$ are the weighted sums of squared residuals before and after adding the trial orbit.
After including the dominant Keplerian orbit in each baseline model, we repeat the search and find peaks at 1149.33 d in the RVs and 45.64 d in the AL astrometry.

\begin{figure}[!htbp]
    \centering
    \includegraphics[width=\columnwidth]{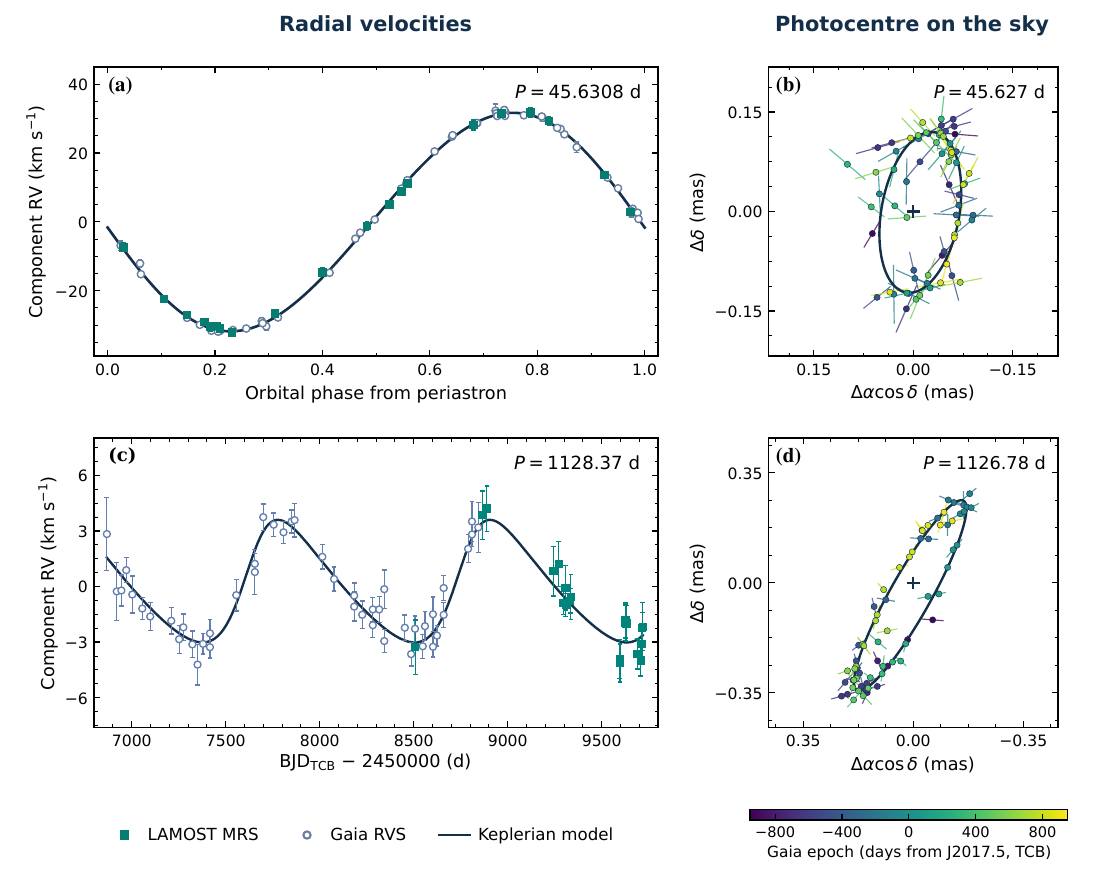}
    \caption{
    Independent double-Keplerian fits to the RVs and \textit{Gaia} astrometry of J132900.
    After subtracting the instrumental zero points and the other orbital component, we plot the short-period RVs against orbital phase (a) and the long-period RVs against time (c).
    Panels (b) and (d) show the corresponding projected photocentre orbits, with points coloured by observation epoch.}
    \label{fig_10}
\end{figure}

We use the peaks as starting values for independent double-Keplerian fits to the RVs and AL astrometry (Fig.~\ref{fig_10}).
The fitted periods can differ from the grid peaks because each fit simultaneously optimizes both periods and eccentricities.
The RVs yield periods of 45.6308 and 1128.37 d, and the AL astrometry yields 45.627 and 1126.78 d.
%
Combining the LAMOST and \textit{Gaia} RVs extends the observational baseline to 2851 d, revealing about 2.5 cycles of the long-period variation after subtraction of the short-period component (Fig.~\ref{fig_10} c).
The independent recovery of both periods supports the interpretation of J132900 as a hierarchical triple.


\subsection{Candidates for Follow-up Observations}

J061923 is the only system with both a best-fit companion mass above $M_{\rm Ch}$ and a $G$-band flux deficit (Section~5.1).
Its inferred companion mass of $2.475_{-0.189}^{+0.170}\,M_\odot$ makes it a candidate for a massive neutron star or a low-mass black hole.
Given the sensitivity of this interpretation to $M_1$, high-resolution spectroscopy could help constrain the primary mass and reveal secondary lines.
J031324 and J034116 also warrant follow-up given their companion masses of $2.419_{-0.163}^{+0.108}$ and $3.437_{-0.992}^{+0.257}\,M_\odot$, respectively.
The apparent flux excess in J031324 motivates a search for a luminous companion.
J050636 hosts a massive but relatively faint companion with $M_2=3.635_{-0.567}^{+0.262}\,M_\odot$ and $\beta_G=11.40_{-3.06}^{+3.05}\%$ (Li et al. 2026, in preparation).
Multiband photometry could reveal possible eclipses and further constrain the companion's nature.

UV spectroscopy of J084437 could test whether a white dwarf of mass $0.844_{-0.020}^{+0.019}\,M_\odot$ accounts for the FUV excess (Section 5.2).
J084314 and J075701 show flux deficits and may host massive white dwarfs, with companion masses of $1.084_{-0.051}^{+0.081}$ and $1.125_{-0.061}^{+0.043}\,M_\odot$, respectively.
J030035 has a comparable companion mass ($1.072_{-0.070}^{+0.120}\,M_\odot$) but shows no significant flux deficit.
J060228 shows a flux deficit and has a companion mass close to $M_{\rm Ch}$ ($1.406_{-0.035}^{+0.032}\,M_\odot$).

We are investigating the orbital architecture of the candidate hierarchical triple J132900 (Section~5.3) in a separate study.
The companions in J030010 and J061815 contribute an estimated 25.5\% and 26.2\% of the total \textit{Gaia} $G$-band flux, respectively.
Spectral disentangling of high-resolution spectra obtained at multiple orbital phases could reveal secondary lines and help identify false positives in compact-object searches.

\section{Summary and Conclusions}

In this work, we revisit the 74 compact-object binary candidates reported by \citet{2026ApJ..1004...83L} using \textit{Gaia} DR4 epoch astrometry and multi-epoch RVs from the LAMOST DR13 MRS.
We obtain 62 joint orbital solutions, of which 47 satisfy our quality criteria.
For 14 of these 47 systems, we retrieved no astrometric orbital solution from the \textit{Gaia} DR4 catalogue.
%
Our orbital solutions generally agree with those reported in \textit{Gaia} DR4 for 33 systems.
The joint analysis also yields well-constrained orbits for 14 systems for which no astrometric orbital solutions were retrieved from the \textit{Gaia} DR4 catalogue.

The dynamical companion masses of the 47 systems range from $0.47$ to $3.64\,M_\odot$, with a median of $0.76\,M_\odot$.
Nine systems have best-fit companion masses above $M_{\rm Ch}$, and in eight cases, the entire 68\% uncertainty interval lies above this limit.
%
%
Combining photocentric and spectroscopic orbits with zero-point-corrected parallaxes allows us to constrain the companions' $G$-band flux fractions.
Six systems exhibit flux deficits relative to single main-sequence companions of the same mass.
%
Among these six systems, only J061923 has a companion mass above $M_{\rm Ch}$ ($2.475 \,M_\odot$), with a $G$-band flux fraction of $4.01_{-2.43}^{+2.36} \%$.
The inferred flux deficit depends on the adopted primary mass.
%
For J050636, the inferred $G$-band flux fraction of $11.40_{-3.06}^{+3.05}\%$ suggests that the companion contributes appreciable light.
%
The far-UV excess in J084437 supports the presence of a white dwarf companion.
%
%
For J132900, independent double-Keplerian fits to the RVs and astrometry recover periods near 45.6 and 1130 d, suggesting a hierarchical triple.

Combining epoch astrometry with multi-epoch spectroscopy breaks the mass--inclination degeneracy and helps identify companions that are unusually faint for their dynamical masses.
%
Extending this approach to larger spectroscopic binary samples could improve the selection of dormant compact-object candidates and help identify unresolved multiple systems.
High-resolution spectroscopy, spectral disentangling, and multiband photometry can help identify luminous companions, while ultraviolet, X-ray, and radio observations can further constrain the nature of compact-object candidates.


\section*{Acknowledgments}

We thank Mikhail Kovalev and Haihao Shi for their valuable discussions and helpful suggestions.
This work was supported by the International Partnership Program of the Chinese Academy of Sciences (grant No. 020GJHZ2023030GC), the Yunnan Fundamental Research Projects (grant Nos. 202503AP140013, 202401AS070046, and 202501AS070055), the National Natural Science Foundation of China (grant No. 12573038), and the Yunnan Revitalization Talent Support Program.
This work has made use of data from the European Space Agency (ESA) mission \textit{Gaia}\footnote{\url{https://www.cosmos.esa.int/gaia}}, 
processed by the \textit{Gaia} Data Processing and Analysis Consortium (DPAC)\footnote{\url{https://www.cosmos.esa.int/web/gaia/dpac/consortium}}.
Funding for the DPAC has been provided by national institutions, in particular the institutions participating in the \textit{Gaia} Multilateral Agreement.
This work made use of the data from LAMOST (Large Sky Area  Multi-Object Fiber Spectroscopic Telescope, also known as the Guoshoujing Telescope)\footnote{\url{https://cstr.cn/31118.02.LAMOST}}.
LAMOST is a Chinese national mega-science facility, operated  by National Astronomical Observatories, Chinese Academy of Sciences.
During the preparation of this work, the author(s) used some generative AI tools to refine the manuscript language and assist in developing code routines for the data analysis. After using these tools, the author(s) reviewed and edited the content, verified all code outputs, and took full responsibility for the publication's content.
%

\appendix

\section{Orbital Solutions and Companion Properties}
\label{app:orbits}

Tables~\ref{tab:1}--\ref{tab:3} list the orbital parameters and companion properties of the systems in Groups A, B, and C, respectively.
Figures~\ref{fig:groupA_orbits}--\ref{fig:groupC_orbits} show the joint orbital fits for the 47 systems satisfying our quality criteria, following the order of the corresponding tables.
The left panels show the projected photocentric orbits, with each point combining a \textit{Gaia} AL measurement and the model-predicted AC coordinate.
The right panels show the phase-folded RVs relative to the respective instrumental zero points.
Where available, \textit{Gaia} RVs are shown for comparison only and were excluded from the joint fits.
Error bars represent formal $1\sigma$ uncertainties.

\begin{table*}[p]
\centering
\caption{Comparison of orbital solutions and companion properties for Group A.}
\label{tab:1}
\setlength{\tabcolsep}{2.0pt}
\renewcommand{\arraystretch}{1.65}
\fontsize{8.5}{10.5}\selectfont
\begin{tabular*}{\textwidth}{@{\extracolsep{\fill}}lccccccc@{}}
\toprule
 & \multicolumn{2}{c}{$P$ (d)} & \multicolumn{2}{c}{$i$ (deg)}
 & \multicolumn{2}{c}{$M_2$ ($M_\odot$)} & $\beta_G$ \\
\cmidrule(lr){2-3}\cmidrule(lr){4-5}\cmidrule(lr){6-7}
Target & This work & Gaia & This work & Gaia & This work & Gaia & (\%) \\
\midrule
J043457 
& $563.124_{-2.254}^{+2.437}$ 
& $574.393_{-8.469}^{+8.469}$ 
& $68.13_{-3.77}^{+3.59}$ 
& $67.78_{-4.24}^{+4.24}$ 
& $1.431_{-0.300}^{+0.146}$ 
& $1.428_{-0.345}^{+0.279}$ 
& 
$14.12_{-3.34}^{+3.72}$ \\

J064915 
& $247.557_{-0.169}^{+0.174}$ 
& $247.211_{-0.314}^{+0.314}$ 
& $70.99_{-0.50}^{+0.50}$ 
& $70.47_{-0.66}^{+0.66}$ 
& $0.503_{-0.031}^{+0.026}$ 
& $[0.299,\,0.950]$ 
& 
$9.79_{-1.58}^{+1.58}$ \\

J075559 
& $30.321_{-0.003}^{+0.003}$ 
& $30.325_{-0.021}^{+0.021}$ 
& $64.70_{-7.15}^{+6.96}$
& $68.02_{-7.72}^{+7.72}$ 
& $0.622_{-0.044}^{+0.067}$ 
& $[0.625,\,3.566]$ 
& 
$-3.58_{-5.88}^{+5.47}$ \\

J075701 & $424.582_{-0.439}^{+0.443}$ 
& $424.151_{-0.713}^{+0.713}$ 
& $102.60_{-0.59}^{+0.56}$ 
& $102.61_{-0.62}^{+0.62}$ 
& $1.125_{-0.061}^{+0.043}$ 
& $1.002_{-0.089}^{+0.081}$ 
& 
$0.57_{-1.19}^{+1.19}$ \\

J083758 
& $75.301_{-0.032}^{+0.033}$ 
& $75.451_{-0.148}^{+0.148}$ 
& $140.55_{-7.19}^{+8.39}$ 
& $137.14_{-10.33}^{+10.33}$ 
& $1.272_{-0.236}^{+0.513}$ 
& $[0.818,\,2.644]$ 
& 
$6.55_{-9.50}^{+14.07}$ \\

J083856 
& $168.759_{-0.182}^{+0.181}$ 
& $169.364_{-0.822}^{+0.822}$ 
& $68.17_{-3.77}^{+3.70}$ 
& $66.71_{-5.12}^{+5.12}$ 
& $0.601_{-0.032}^{+0.038}$ 
& $0.506_{-0.136}^{+0.149}$ 
& 
$4.64_{-2.77}^{+2.88}$ \\

J084607 
& $267.497_{-0.364}^{+0.364}$ 
& $266.993_{-0.785}^{+0.785}$ 
& $85.74_{-2.37}^{+2.45}$ 
& $83.71_{-2.65}^{+2.65}$ 
& $0.697_{-0.047}^{+0.060}$ 
& $[0.479,\,0.544]$ 
& 
$10.18_{-1.83}^{+1.82}$ \\

J084901 
& $865.725_{-3.278}^{+3.319}$ 
& $876.269_{-10.288}^{+10.288}$ 
& $101.83_{-3.23}^{+3.02}$ 
& $102.13_{-3.31}^{+3.31}$ 
& $0.469_{-0.056}^{+0.082}$ 
& $[0.425,\,2.958]$ 
& 
$0.00_{-1.69}^{+1.58}$ \\

J084940 
& $66.995_{-0.015}^{+0.014}$ 
& $66.946_{-0.043}^{+0.043}$ 
& $69.01_{-2.64}^{+2.63}$ 
& $68.50_{-2.97}^{+2.97}$ 
& $0.667_{-0.019}^{+0.026}$ 
& $0.602_{-0.115}^{+0.132}$ 
& 
$7.79_{-1.79}^{+1.88}$ \\

J085418 
& $65.063_{-0.016}^{+0.016}$ 
& $65.217_{-0.124}^{+0.124}$ 
& $71.06_{-4.19}^{+4.07}$ 
& $72.54_{-4.68}^{+4.68}$ 
& $0.493_{-0.024}^{+0.030}$ 
& $[0.408,\,1.606]$ 
& 
$3.03_{-3.21}^{+3.06}$ \\

J090321 
& $89.770_{-0.041}^{+0.040}$ 
& $89.337_{-0.198}^{+0.198}$ 
& $92.11_{-4.01}^{+4.42}$ 
& $92.07_{-4.21}^{+4.21}$ 
& $0.581_{-0.016}^{+0.025}$ 
& $[0.521,\,3.204]$ 
& 
$1.51_{-2.67}^{+2.50}$ \\

J090658 
& $52.157_{-0.012}^{+0.012}$ 
& $52.084_{-0.146}^{+0.146}$ 
& $85.48_{-4.88}^{+4.80}$
& $87.26_{-4.61}^{+4.61}$ 
& $0.534_{-0.011}^{+0.020}$
& $[0.373,\,1.774]$ 
& 
$2.68_{-4.49}^{+4.02}$ \\

J104507 
& $202.231_{-0.138}^{+0.134}$ 
& $202.777_{-0.886}^{+0.886}$ 
& $82.82_{-1.63}^{+1.55}$ 
& $82.79_{-1.70}^{+1.70}$ 
& $0.501_{-0.027}^{+0.016}$ 
& $0.445_{-0.145}^{+0.159}$ 
& 
$3.67_{-1.25}^{+1.35}$ \\

J104542 
& $146.324_{-0.064}^{+0.068}$ 
& $146.272_{-0.200}^{+0.200}$ 
& $119.04_{-2.20}^{+2.28}$ 
& $118.33_{-2.73}^{+2.73}$ 
& $0.695_{-0.035}^{+0.044}$ 
& $0.830_{-0.054}^{+0.070}$ 
& 
$-4.61_{-3.27}^{+3.25}$ \\

J104912 
& $98.127_{-0.031}^{+0.031}$ 
& $98.211_{-0.308}^{+0.308}$ 
& $95.63_{-5.11}^{+4.71}$ 
& $98.70_{-5.79}^{+5.79}$ 
& $0.750_{-0.031}^{+0.038}$ 
& $[0.423,\,2.344]$ 
& 
$7.43_{-2.68}^{+2.48}$ \\

J115407 
& $189.730_{-0.114}^{+0.114}$ 
& $189.651_{-0.486}^{+0.486}$ 
& $94.26_{-2.05}^{+1.99}$ 
& $94.15_{-2.43}^{+2.43}$ 
& $0.525_{-0.021}^{+0.023}$ 
& $0.424_{-0.126}^{+0.140}$ 
& 
$4.67_{-2.01}^{+1.83}$ \\

J115806 
& $247.544_{-0.422}^{+0.426}$ 
& $247.814_{-0.569}^{+0.569}$ 
& $85.66_{-1.62}^{+1.70}$ 
& $85.07_{-1.69}^{+1.69}$
& $0.558_{-0.025}^{+0.030}$
& $[0.529,\,1.071]$
& 
$0.62_{-1.38}^{+1.45}$ \\

J142728 
& $515.640_{-0.958}^{+0.950}$ 
& $514.168_{-1.364}^{+1.364}$ 
& $101.07_{-0.82}^{+0.74}$
& $101.18_{-0.81}^{+0.81}$
& $0.703_{-0.032}^{+0.035}$ 
& $0.843_{-0.044}^{+0.044}$ 
& 
$15.24_{-0.98}^{+0.97}$ \\

\addlinespace[3pt]
\midrule[0.35pt]
\addlinespace[3pt]
J062027$^{*}$ 
& $406.615_{-1.390}^{+1.395}$ 
& $410.548_{-2.973}^{+2.973}$ 
& $34.38_{-10.65}^{+10.64}$ 
& $44.01_{-11.45}^{+11.45}$ 
& $3.129_{-0.852}^{+2.247}$ 
& $2.537_{-0.454}^{+1.129}$ 
& -- \\
J064430$^{*}$ 
& $470.408_{-5.047}^{+5.355}$ 
& $468.939_{-4.529}^{+4.529}$ 
& $102.67_{-7.01}^{+6.71}$
& $105.56_{-6.97}^{+6.97}$ 
& $1.261_{-0.338}^{+0.352}$ 
& $[0.630,\,0.930]$
& -- \\
J084743$^{*}$ 
& $170.615_{-0.188}^{+0.192}$ 
& $171.001_{-0.475}^{+0.475}$ 
& $69.03_{-4.83}^{+4.55}$ 
& $69.76_{-5.09}^{+5.09}$
& $0.580_{-0.042}^{+0.051}$ 
& $0.568_{-0.142}^{+0.161}$
& -- \\
J085059$^{*}$ 
& $414.014_{-0.948}^{+0.911}$ 
& $410.858_{-2.260}^{+2.260}$ 
& $81.46_{-2.68}^{+2.60}$ 
& $83.92_{-3.05}^{+3.05}$ 
& $0.572_{-0.033}^{+0.033}$
& $0.470_{-0.128}^{+0.140}$ 
& -- \\
J114849$^{*}$ 
& $61.748_{-0.020}^{+0.020}$ 
& $61.711_{-0.071}^{+0.071}$ 
& $118.30_{-3.57}^{+3.75}$ 
& $115.92_{-3.71}^{+3.71}$ 
& $0.701_{-0.036}^{+0.050}$ 
& $[0.450,\,1.540]$ 
& -- \\
J120015$^{*}$ 
& $323.379_{-0.706}^{+0.729}$ 
& $323.426_{-0.886}^{+0.886}$
& $79.30_{-1.62}^{+1.57}$
& $79.09_{-1.67}^{+1.67}$ 
& $0.400_{-0.031}^{+0.037}$
& $[0.375,\,0.815]$ 
& -- \\
\addlinespace[3pt]
\midrule[0.35pt]
\addlinespace[3pt]
J132900$^{\ddagger}$
& $45.615_{-0.021}^{+0.020}$ 
& $1136.550_{-17.552}^{+17.552}$ 
& -- 
& $92.74_{-3.13}^{+3.13}$ 
& -- 
& $0.788_{-0.155}^{+0.160}$
& -- \\
\bottomrule
\end{tabular*}
\par\medskip
\begin{minipage}{\textwidth}
\fontsize{8}{9.5}\selectfont
\raggedright
\textit{Notes.} 
%
We report best-fit $P$ and $i$, the corresponding $M_2$ for the adopted $M_1$, and the median $\beta_G$ derived using zero-point-corrected parallaxes (Section 3.3).
%
Our uncertainties span the 16th--84th percentiles.
Gaia $P$ and $i$ uncertainties are formal errors, and $M_2$ bounds are catalogue values.
Brackets denote mass ranges without point estimates.
Negative $\beta_G$ values are retained as diagnostics.
$^{*}$ Joint solutions that failed the quality criteria are shown for comparison only.
%
%
$^{\ddagger}$ LAMOST RV-only period for J132900, see Section~5.3 for the double-Keplerian fits.
%
Dashes indicate unavailable or unreported values.

\end{minipage}
\end{table*}

\begin{table*}[p]
\centering
\caption{Comparison of orbital solutions and companion properties for Group B.}
\label{tab:2}
\fontsize{8}{10.5}\selectfont
\setlength{\tabcolsep}{1.4pt}
\renewcommand{\arraystretch}{1.85}

\begin{tabular*}{\textwidth}{@{\extracolsep{\fill}}lccccccccc@{}}
\toprule
& \multicolumn{2}{c}{$P$ (d)}
& \multicolumn{2}{c}{$i$ (deg)}
& \multicolumn{2}{c}{$K_1$ (km s$^{-1}$)}
& \multicolumn{2}{c}{$M_2$ ($M_\odot$)}
& $\beta_G$ \\
\cmidrule(lr){2-3}
\cmidrule(lr){4-5}
\cmidrule(lr){6-7}
\cmidrule(lr){8-9}
Target
& This work & Gaia
& This work & Gaia
& This work & Gaia
& This work & Gaia
& (\%) \\
\midrule

J060228
& $120.805_{-0.019}^{+0.019}$
& $120.848_{-0.040}^{+0.040}$
& $98.89_{-0.51}^{+0.52}$
& $98.65_{-0.54}^{+0.54}$
& $32.35_{-0.31}^{+0.31}$
& $32.18_{-0.43}^{+0.43}$
& $1.406_{-0.035}^{+0.032}$
& $1.347_{-0.058}^{+0.058}$
& 
$8.88_{-0.90}^{+0.91}$ \\

J084314
& $1211.164_{-1.560}^{+1.603}$
& $1213.616_{-2.288}^{+2.288}$
& $97.57_{-0.40}^{+0.38}$
& $97.65_{-0.43}^{+0.43}$
& $13.61_{-0.25}^{+0.24}$
& $11.90_{-1.02}^{+1.02}$
& $1.084_{-0.051}^{+0.081}$
& $0.886_{-0.115}^{+0.122}$
& 
$7.17_{-1.03}^{+1.07}$ \\

J030010
& $231.482_{-0.189}^{+0.189}$
& $231.340_{-0.389}^{+0.389}$
& $82.87_{-2.42}^{+2.55}$
& $84.08_{-2.92}^{+2.92}$
& $22.16_{-0.67}^{+0.72}$
& $21.64_{-0.93}^{+0.93}$
& $1.209_{-0.196}^{+0.217}$
& $1.615_{-0.104}^{+0.106}$
& 
$25.47_{-2.42}^{+2.81}$ \\

J031324
& $293.433_{-0.418}^{+0.446}$
& $293.351_{-0.116}^{+0.116}$
& $73.25_{-1.92}^{+1.90}$
& $74.53_{-2.10}^{+2.10}$
& $30.32_{-0.75}^{+0.76}$
& $30.29_{-0.69}^{+0.69}$
& $2.419_{-0.163}^{+0.108}$
& $3.552_{-0.154}^{+0.162}$
& 
$19.65_{-2.16}^{+2.07}$ \\

J024859
& $462.702_{-0.982}^{+0.967}$
& $461.165_{-0.579}^{+0.579}$
& $92.16_{-1.97}^{+1.88}$
& $92.20_{-1.89}^{+1.89}$
& $14.66_{-0.40}^{+0.40}$
& $13.91_{-0.32}^{+0.32}$
& $0.796_{-0.096}^{+0.077}$
& $0.633_{-0.030}^{+0.030}$
& 
$2.44_{-1.99}^{+1.99}$ \\

J030035
& $528.945_{-1.266}^{+1.245}$
& $528.309_{-1.314}^{+1.314}$
& $129.00_{-1.72}^{+1.80}$
& $127.70_{-1.79}^{+1.79}$
& $13.84_{-0.60}^{+0.68}$
& $12.88_{-0.72}^{+0.72}$
& $1.072_{-0.070}^{+0.120}$
& $1.106_{-0.121}^{+0.135}$
& 
$8.61_{-3.00}^{+2.99}$ \\

J034116
& $487.137_{-1.156}^{+1.129}$
& $486.643_{-0.718}^{+0.718}$
& $57.56_{-3.20}^{+3.18}$
& $57.59_{-3.12}^{+3.12}$
& $21.15_{-0.62}^{+0.59}$
& $20.98_{-1.04}^{+1.04}$
& $3.437_{-0.992}^{+0.257}$
& --
& 
$15.44_{-3.11}^{+3.95}$ \\

J044741
& $282.333_{-0.344}^{+0.362}$
& $282.898_{-0.407}^{+0.407}$
& $125.42_{-1.82}^{+1.90}$
& $124.87_{-2.31}^{+2.31}$
& $16.89_{-0.50}^{+0.54}$
& $16.80_{-0.61}^{+0.61}$
& $1.146_{-0.182}^{+0.122}$
& $1.139_{-0.108}^{+0.125}$
& 
$11.23_{-2.57}^{+2.66}$ \\

J054945
& $414.915_{-1.001}^{+1.028}$
& $415.187_{-1.428}^{+1.428}$
& $112.98_{-1.00}^{+1.03}$
& $111.25_{-0.95}^{+0.95}$
& $13.68_{-0.47}^{+0.52}$
& $13.21_{-0.55}^{+0.55}$
& $0.806_{-0.045}^{+0.050}$
& $0.723_{-0.060}^{+0.060}$
& 
$8.83_{-1.77}^{+1.77}$ \\

J061923
& $196.305_{-0.137}^{+0.131}$
& $196.552_{-0.261}^{+0.261}$
& $59.79_{-1.94}^{+1.83}$
& $61.50_{-1.94}^{+1.94}$
& $31.56_{-1.07}^{+1.07}$
& $30.76_{-0.78}^{+0.78}$
& $2.475_{-0.189}^{+0.170}$
& $1.697_{-0.153}^{+0.168}$
& 
$4.01_{-2.43}^{+2.36}$ \\

J062749
& $305.778_{-0.685}^{+0.706}$
& $305.705_{-0.580}^{+0.580}$
& $82.92_{-4.71}^{+5.03}$
& $85.18_{-4.96}^{+4.96}$
& $20.08_{-0.63}^{+0.68}$
& $21.00_{-1.03}^{+1.03}$
& $1.592_{-0.401}^{+0.101}$
& $1.665_{-0.161}^{+0.175}$
& 
$5.96_{-2.66}^{+2.70}$ \\

J084437
& $142.884_{-0.027}^{+0.027}$
& $142.901_{-0.042}^{+0.042}$
& $94.94_{-0.53}^{+0.56}$
& $95.15_{-0.60}^{+0.60}$
& $21.98_{-0.26}^{+0.27}$
& $21.65_{-0.36}^{+0.36}$
& $0.844_{-0.020}^{+0.019}$
& $0.801_{-0.038}^{+0.040}$
& 
$1.57_{-0.56}^{+0.55}$ \\

J084925
& $114.609_{-0.033}^{+0.034}$
& $114.673_{-0.045}^{+0.045}$
& $75.07_{-1.19}^{+1.18}$
& $74.74_{-1.34}^{+1.34}$
& $21.02_{-0.30}^{+0.30}$
& $20.83_{-0.38}^{+0.38}$
& $0.800_{-0.020}^{+0.022}$
& $0.703_{-0.029}^{+0.029}$
& 
$9.37_{-0.86}^{+0.80}$ \\

J114552
& $138.837_{-0.040}^{+0.043}$
& $138.932_{-0.154}^{+0.154}$
& $80.22_{-2.05}^{+1.92}$
& $80.86_{-2.18}^{+2.18}$
& $20.15_{-0.23}^{+0.22}$
& $20.89_{-0.95}^{+0.95}$
& $0.702_{-0.015}^{+0.020}$
& $0.751_{-0.052}^{+0.052}$
& 
$10.39_{-0.91}^{+0.83}$ \\

J140746
& $498.384_{-1.909}^{+1.905}$
& $495.718_{-2.936}^{+2.936}$
& $74.34_{-3.35}^{+3.33}$
& $74.06_{-3.41}^{+3.41}$
& $13.81_{-0.31}^{+0.34}$
& $13.44_{-1.23}^{+1.23}$
& $0.741_{-0.098}^{+0.132}$
& $0.781_{-0.118}^{+0.124}$
& 
$4.78_{-2.82}^{+2.78}$ \\

\addlinespace[3pt]
\midrule[0.35pt]
\addlinespace[3pt]

J025948$^{*}$
& $324.898_{-0.428}^{+0.427}$
& $325.066_{-0.242}^{+0.242}$
& $107.34_{-2.76}^{+2.70}$
& $107.71_{-2.82}^{+2.82}$
& $28.39_{-0.65}^{+0.70}$
& $28.54_{-1.03}^{+1.03}$
& $1.377_{-0.060}^{+0.073}$
& $2.871_{-0.182}^{+0.203}$
& -- \\

J030058$^{*}$
& $37.575_{-0.008}^{+0.008}$
& $37.554_{-0.005}^{+0.005}$
& $88.78_{-4.34}^{+4.07}$
& $90.12_{-3.92}^{+3.92}$
& $36.49_{-0.62}^{+0.62}$
& $36.33_{-0.53}^{+0.53}$
& $0.798_{-0.017}^{+0.041}$
& --
& -- \\

J050207$^{*}$
& $1070.575_{-14.050}^{+13.986}$
& $1064.129_{-8.991}^{+8.991}$
& $97.79_{-2.68}^{+2.51}$
& $96.77_{-2.43}^{+2.43}$
& $18.92_{-2.59}^{+2.88}$
& $18.05_{-1.20}^{+1.20}$
& $2.329_{-0.801}^{+0.479}$
& $2.562_{-0.235}^{+0.243}$
& -- \\

J041014$^{*}$
& $157.985_{-0.174}^{+0.181}$
& $158.071_{-0.145}^{+0.145}$
& $71.53_{-4.48}^{+4.14}$
& $71.83_{-4.84}^{+4.84}$
& $26.43_{-1.90}^{+2.03}$
& $27.23_{-1.14}^{+1.14}$
& $2.019_{-0.366}^{+0.232}$
& $2.031_{-0.162}^{+0.206}$
& -- \\

J091705$^{*}$
& $110.106_{-0.033}^{+0.034}$
& $110.078_{-0.084}^{+0.084}$
& $105.62_{-1.87}^{+1.81}$
& $104.99_{-1.23}^{+1.23}$
& $24.99_{-0.42}^{+0.43}$
& $24.33_{-1.28}^{+1.28}$
& $0.652_{-0.016}^{+0.021}$
& $0.638_{-0.057}^{+0.060}$
& -- \\

\bottomrule
\end{tabular*}

\par\medskip
\begin{minipage}{\textwidth}
\fontsize{8}{10}\selectfont
\raggedright
\textit{Notes.}
We report best-fit $P$, $i$, and $K_1$, the corresponding $M_2$ for the adopted $M_1$, and the median $\beta_G$ derived using zero-point-corrected parallaxes (Section~3.3).
Our uncertainties span the 16th--84th percentiles.
Gaia $P$, $i$, and $K_1$ uncertainties are formal errors, and $M_2$ bounds are catalogue values.
%
%
Negative $\beta_G$ values are retained as diagnostics.
$^{*}$ Joint solutions that failed the quality criteria are shown for comparison only.
%
Dashes indicate unavailable or unreported values.
\end{minipage}
\end{table*}

\begin{table*}[p]
\centering
\caption{Comparison of orbital solutions and companion properties for Group C.}
\label{tab:3}
\fontsize{8}{10.5}\selectfont
\setlength{\tabcolsep}{1.4pt}
\renewcommand{\arraystretch}{1.65}
\begin{tabular*}{\textwidth}{@{\extracolsep{\fill}}lcccccccc@{}}
\toprule
& \multicolumn{3}{c}{$P$ (d)}
& \multicolumn{2}{c}{$K_1$ (km s$^{-1}$)}
& $i$ (deg) & $M_2$ ($M_\odot$) & $\beta_G$ \\
\cmidrule(lr){2-4}\cmidrule(lr){5-6}
Target & This work & Liu \& Gu & Gaia & This work & Liu \& Gu
       & This work & This work & (\%) \\
\midrule
J035243 
&$223.933_{-0.100}^{+0.096}$ 
& $224.4_{-0.1}^{+0.1}$ 
& $223.842_{-0.482}^{+0.482}$ 
& $14.86_{-0.55}^{+0.55}$ 
& $15.6_{-0.1}^{+0.1}$ 
& $119.99_{-0.81}^{+0.83}$ 
& $0.690_{-0.036}^{+0.038}$ 
& 
$7.81_{-1.57}^{+1.53}$ \\

J044227 
& $453.277_{-0.953}^{+0.961}$ 
& $452.7_{-0.9}^{+0.8}$ 
& $452.575_{-5.881}^{+5.881}$ 
& $15.60_{-0.87}^{+0.86}$ 
& $15.6_{-0.3}^{+0.3}$ 
& $137.41_{-2.65}^{+2.83}$ 
& $2.112_{-0.600}^{+0.392}$ 
& 
$11.95_{-4.35}^{+4.86}$ \\

J050636 
& $227.262_{-0.342}^{+0.346}$ 
& $227.3_{-0.1}^{+0.1}$ 
& $227.345_{-0.468}^{+0.468}$ 
& $28.39_{-0.71}^{+0.72}$ 
& $28.5_{-0.2}^{+0.2}$ 
& $92.10_{-5.98}^{+6.55}$ 
& $3.635_{-0.567}^{+0.262}$ 
& 
$11.40_{-3.06}^{+3.05}$ \\

J055223 
& $56.411_{-0.013}^{+0.013}$ 
& $56.4_{-0.1}^{+0.1}$ 
& $56.413_{-0.025}^{+0.025}$ 
& $36.28_{-0.37}^{+0.36}$ 
& $36.2_{-0.1}^{+0.1}$ 
& $52.29_{-14.87}^{+14.64}$ 
& $3.378_{-0.620}^{+1.621}$ 
& 
$20.23_{-7.48}^{+12.32}$ \\

J055726 
& $197.204_{-0.244}^{+0.246}$ 
& $197.0_{-0.1}^{+0.1}$ 
& $197.088_{-0.250}^{+0.250}$ 
& $24.95_{-0.74}^{+0.77}$ 
& $24.7_{-0.2}^{+0.2}$ 
& $102.82_{-5.33}^{+5.56}$ 
& $1.733_{-0.085}^{+0.115}$ 
& 
$11.17_{-3.05}^{+2.93}$ \\

J061815 
& $151.896_{-0.119}^{+0.116}$ 
& $152.0_{-0.1}^{+0.1}$ 
& $152.075_{-0.442}^{+0.442}$ 
& $28.25_{-0.51}^{+0.51}$ 
& $26.3_{-0.2}^{+0.2}$ 
& $92.40_{-8.40}^{+8.01}$ 
& $1.835_{-0.069}^{+0.114}$ 
& 
$26.16_{-3.08}^{+2.68}$ \\

J080732 
& $101.848_{-0.055}^{+0.055}$ 
& $101.9_{-0.1}^{+0.1}$ 
& -- 
& $21.54_{-0.54}^{+0.54}$ 
& $21.9_{-0.2}^{+0.1}$ 
& $120.92_{-7.72}^{+8.32}$ 
& $0.764_{-0.081}^{+0.142}$ 
& 
$-0.37_{-8.24}^{+8.32}$ \\

J080858 
& $97.440_{-0.083}^{+0.080}$ 
& $97.8_{-0.1}^{+0.1}$ 
& -- 
& $21.05_{-1.28}^{+1.27}$ 
& $18.4_{-0.3}^{+0.2}$ 
& $70.29_{-14.10}^{+12.84}$ 
& $0.611_{-0.056}^{+0.125}$ 
& 
$12.20_{-6.90}^{+7.24}$ \\

J084407 
& $36.185_{-0.003}^{+0.003}$ 
& $36.2_{-0.1}^{+0.1}$ 
& --
& $37.57_{-0.72}^{+0.73}$ 
& $19.0_{-0.5}^{+0.2}$ 
& $74.47_{-6.73}^{+6.98}$ 
& $0.705_{-0.029}^{+0.047}$ 
& 
$-11.89_{-9.77}^{+9.19}$ \\

J104529 
& $140.320_{-0.254}^{+0.254}$ 
& $140.1_{-0.1}^{+0.1}$
& --
& $12.87_{-0.51}^{+0.48}$ 
& $13.4_{-0.1}^{+0.1}$ 
& $146.23_{-13.30}^{+10.95}$ 
& $0.776_{-0.243}^{+0.566}$ 
& 
$11.04_{-11.44}^{+19.87}$ \\

J112249 
& $187.438_{-0.107}^{+0.101}$ 
& $185.8_{-0.1}^{+0.1}$ 
& --
& $17.66_{-0.48}^{+0.51}$ 
& $15.5_{-0.1}^{+0.1}$ 
& $93.02_{-1.47}^{+1.51}$ 
& $0.759_{-0.057}^{+0.030}$ 
& 
$0.49_{-1.72}^{+1.70}$ \\

J112001
& $213.725_{-0.289}^{+0.288}$ 
& $213.7_{-0.2}^{+0.2}$
& --
& $17.95_{-0.40}^{+0.40}$
& $17.6_{-0.2}^{+0.2}$ 
& $71.44_{-3.35}^{+3.35}$
& $0.670_{-0.032}^{+0.041}$
& 
$8.91_{-3.14}^{+3.20}$ \\

J115641 
& $97.317_{-0.107}^{+0.105}$ 
& $97.1_{-0.1}^{+0.1}$ 
& -- 
& $22.47_{-0.50}^{+0.49}$ 
& $22.1_{-0.2}^{+0.2}$
& $101.12_{-5.16}^{+5.37}$ 
& $0.576_{-0.026}^{+0.037}$
& 
$2.20_{-3.76}^{+3.39}$ \\

J230706 
& $11.1896_{-0.0003}^{+0.0003}$ 
& $11.2_{-0.1}^{+0.1}$ 
& $11.1885_{-0.0006}^{+0.0006}$ 
& $44.13_{-0.39}^{+0.39}$
& $42.6_{-0.1}^{+0.2}$ 
& $77.97_{-11.82}^{+12.04}$ 
& $0.840_{-0.030}^{+0.087}$ 
& 
$3.58_{-5.60}^{+5.57}$ \\

\addlinespace[3pt]
\midrule[0.35pt]
\addlinespace[3pt]
J084423$^{*}$ 
& $451.213_{-1.223}^{+1.162}$ 
& $450.9_{-23.6}^{+3.3}$ 
& -- 
& $18.33_{-1.33}^{+1.39}$ 
& $17.3_{-0.7}^{+0.4}$ 
& $61.12_{-2.04}^{+2.03}$ 
& $1.202_{-0.147}^{+0.171}$
& -- \\
J085354$^{*}$ 
& $245.010_{-0.292}^{+0.290}$ 
& $236.1_{-0.1}^{+0.1}$
& -- 
& $26.01_{-1.33}^{+1.42}$ 
& $30.3_{-0.4}^{+0.3}$
& $118.81_{-4.67}^{+4.91}$
& $1.115_{-0.105}^{+0.135}$ 
& -- \\
J084643$^{*}$ 
& $289.311_{-0.986}^{+0.990}$
& $299.0_{-0.8}^{+0.8}$ 
& -- 
& $19.98_{-1.13}^{+1.23}$
& $19.0_{-0.2}^{+0.3}$ 
& $85.42_{-12.21}^{+12.39}$
& $2.207_{-0.413}^{+0.233}$ 
& -- \\
J085026$^{*}$ 
& $62.607_{-0.040}^{+0.038}$ 
& $62.8_{-0.1}^{+0.1}$ 
& -- 
& $53.35_{-15.01}^{+20.75}$ 
& $26.6_{-0.2}^{+0.2}$
& $91.45_{-7.32}^{+7.48}$ 
& $1.097_{-0.219}^{+0.300}$
& -- \\
\addlinespace[3pt]
\midrule[0.35pt]
\addlinespace[3pt]
J045853 
& $31.175_{-0.008}^{+0.007}$ 
& $31.2_{-0.1}^{+0.1}$ 
& -- 
& $45.35_{-0.71}^{+0.74}$ 
& $44.8_{-0.1}^{+0.1}$ 
& -- 
& -- 
& -- \\
J050259 
& $41.092_{-0.020}^{+0.020}$ 
& $41.1_{-0.1}^{+0.1}$ 
& $41.133_{-0.040}^{+0.040}$ 
& $45.57_{-0.66}^{+0.65}$ 
& $45.9_{-0.2}^{+0.2}$ 
& -- 
& -- 
& -- \\
J091645 
& $152.114_{-0.156}^{+0.160}$ 
& $152.0_{-0.1}^{+0.1}$ 
& -- 
& $23.28_{-0.42}^{+0.44}$ 
& $23.4_{-0.1}^{+0.1}$ 
& -- 
& -- 
& -- \\
J005516$^{\ddagger}$ 
& $356.007_{-0.311}^{+0.330}$ 
& $179.6_{-0.1}^{+0.1}$ 
& -- 
& $25.94_{-1.16}^{+1.26}$ 
& $21.0_{-0.3}^{+0.3}$ 
& --
& -- 
& -- \\
J050447$^{\ddagger}$ 
& $355.673_{-0.828}^{+0.831}$ 
& $177.8_{-0.1}^{+0.1}$ 
& $176.263_{-0.603}^{+0.603}$ 
& $27.86_{-1.96}^{+2.07}$ 
& $26.5_{-0.2}^{+0.1}$
& -- 
& --
& -- \\
J075753 
& $36.063_{-0.017}^{+0.017}$ 
& $36.0_{-0.1}^{+0.1}$ 
& --
& $26.59_{-0.73}^{+0.72}$
& $25.9_{-0.2}^{+0.2}$ 
& --
& -- 
& -- \\
J085424
& $33.346_{-0.006}^{+0.006}$
& $33.4_{-0.1}^{+0.1}$
& --
& $28.39_{-0.51}^{+0.54}$ 
& $26.8_{-3.3}^{+0.2}$ 
& --
& --
& -- \\
J085413 
& $141.462_{-0.147}^{+0.144}$ 
& $140.9_{-0.1}^{+0.1}$ 
& --
& $20.53_{-0.87}^{+0.92}$ 
& $13.7_{-0.2}^{+0.2}$ 
& -- 
& -- 
& -- \\
J104129 
& $186.458_{-0.275}^{+0.268}$ 
& $187.2_{-0.1}^{+0.1}$ 
& -- 
& $18.65_{-0.83}^{+0.87}$ 
& $18.8_{-0.1}^{+0.1}$ 
& --
& --
& -- \\
J104150 
& $77.000_{-0.013}^{+0.014}$ 
& $77.1_{-0.1}^{+0.1}$ 
& -- 
& $25.92_{-0.31}^{+0.33}$ 
& $25.7_{-0.1}^{+0.1}$ 
& -- 
& -- 
& -- \\
\addlinespace[3pt]
\midrule[0.35pt]
\addlinespace[3pt]
J063343
& -- 
& $38.548_{-0.021}^{+0.021}$ 
& -- 
& $2.03_{-0.59}^{+0.22}$
& -- 
& -- \\

\bottomrule
\end{tabular*}
\par\medskip
\begin{minipage}{\textwidth}
\fontsize{8}{10}\selectfont
\raggedright
\textit{Notes.}
We report best-fit $P$, $i$, and $K_1$, the corresponding $M_2$ for the adopted $M_1$, and the median $\beta_G$ derived using zero-point-corrected parallaxes (Section~3.3).
Our uncertainties span the 16th--84th percentiles.
Literature values of $P$ and $K_1$ are from Table~3 of \citet{2026ApJ..1004...83L}.
Gaia periods and their formal errors are from the SB1 catalogue.
Negative $\beta_G$ values are retained as diagnostics.
%
%
The first three blocks list accepted joint fits, rejected joint fits, and RV-only fits.
%
No orbit was fitted for J063343 because only four nights of RV measurements passed our quality cuts.
$^{*}$ Joint solutions that failed the quality criteria are shown for comparison only.
%
$^{\ddagger}$ LAMOST RV-only periods for J005516 and J050447, see Section~5.3 for the periods derived from the combined LAMOST and \textit{Gaia} RVs.
%
Dashes indicate unavailable or unreported values.
\end{minipage}
\end{table*}

\setcounter{figure}{0}

\begin{figure*}[p]
    \centering
    \includegraphics[
        width=\textwidth,
        height=0.90\textheight,
        keepaspectratio
    ]{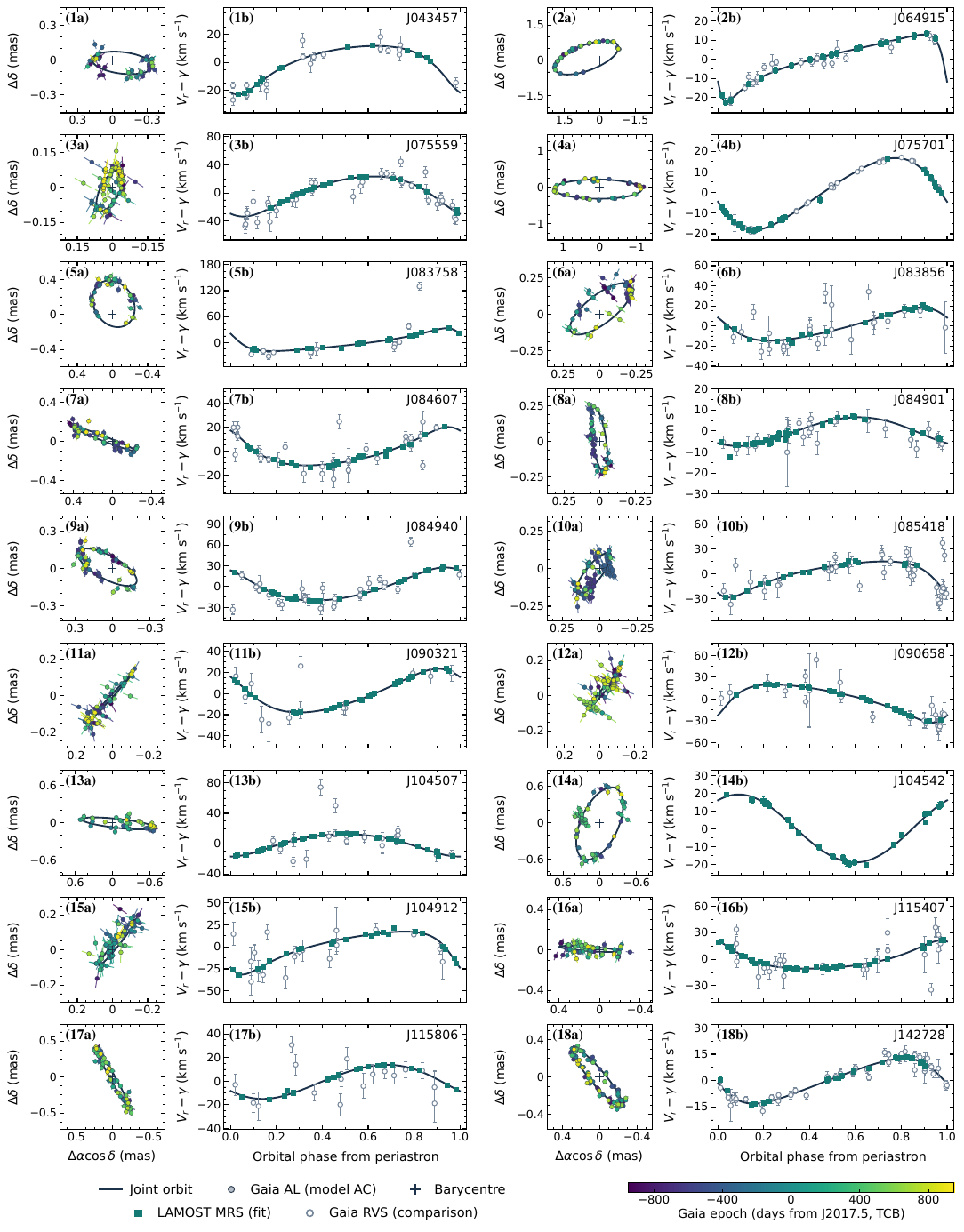}
    \caption{
    Joint orbital fits for the 18 Group A systems that pass the quality criteria.
    Panels (1a)--(18a) show the photocentric orbits, with each point combining a Gaia AL measurement and the model-predicted AC coordinate.
    Panels (1b)--(18b) show the phase-folded RVs relative to the respective velocity zero points.
    Gaia RVs, where available, are shown for comparison only.
    Error bars indicate formal $1\sigma$ uncertainties.
    }
    \label{fig:groupA_orbits}
\end{figure*}

\begin{figure*}[p]
    \centering
    \includegraphics[
        width=\textwidth,
        height=0.90\textheight,
        keepaspectratio
    ]{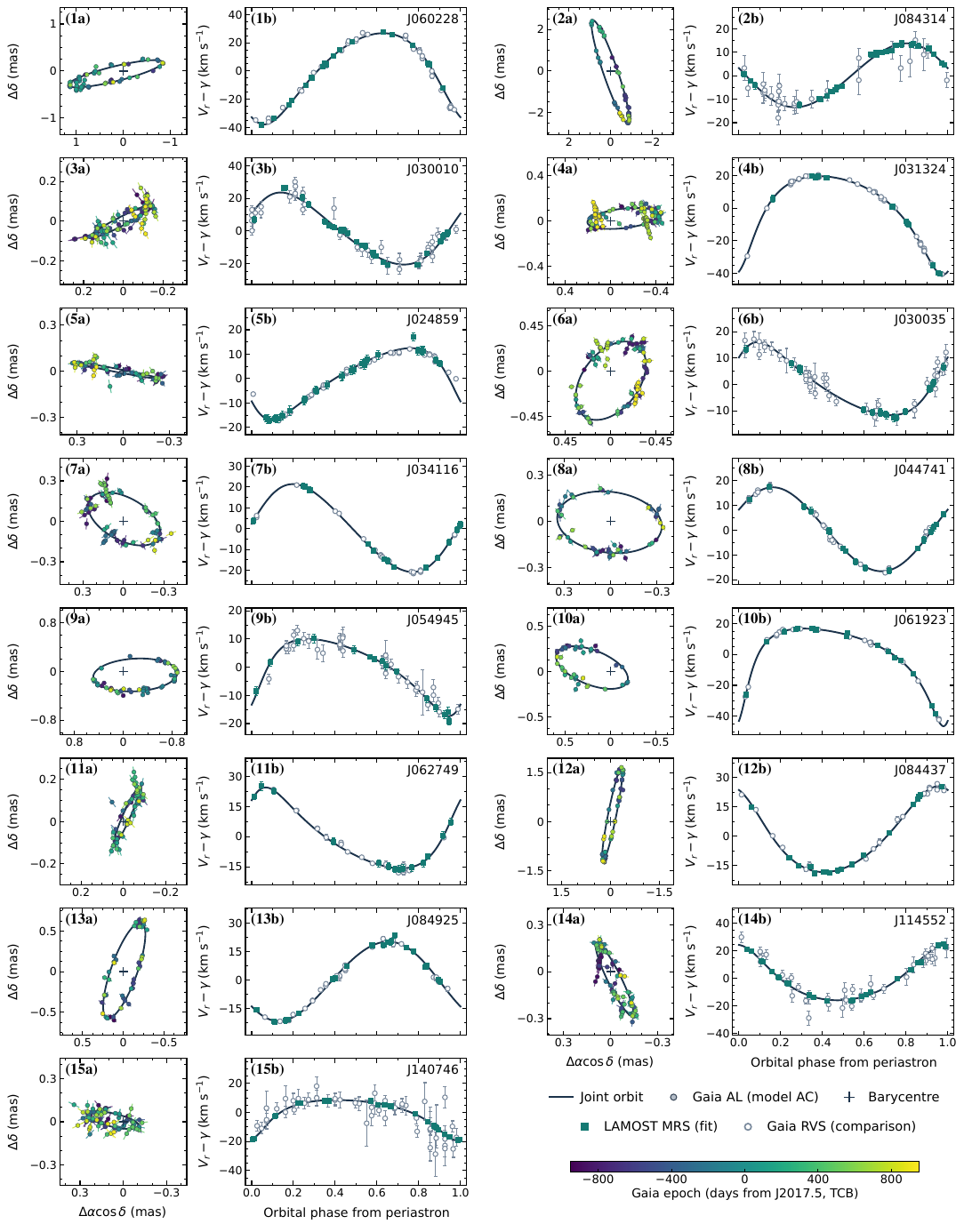}
    \caption{
    Joint orbital fits for the 15 Group~B systems that pass the quality criteria.
    Panels (1a)--(15a) show the photocentric orbits, with each point combining a Gaia AL measurement and the model-predicted AC coordinate.
    Panels (1b)--(15b) show the phase-folded RVs relative to the respective velocity zero points.
    Gaia RVs are shown for comparison only.
    Error bars indicate formal $1\sigma$ uncertainties.
    }
    \label{fig:groupB_orbits}
\end{figure*}

\begin{figure*}[p]
    \centering
    \includegraphics[
        width=\textwidth,
        height=0.92\textheight,
        keepaspectratio
    ]{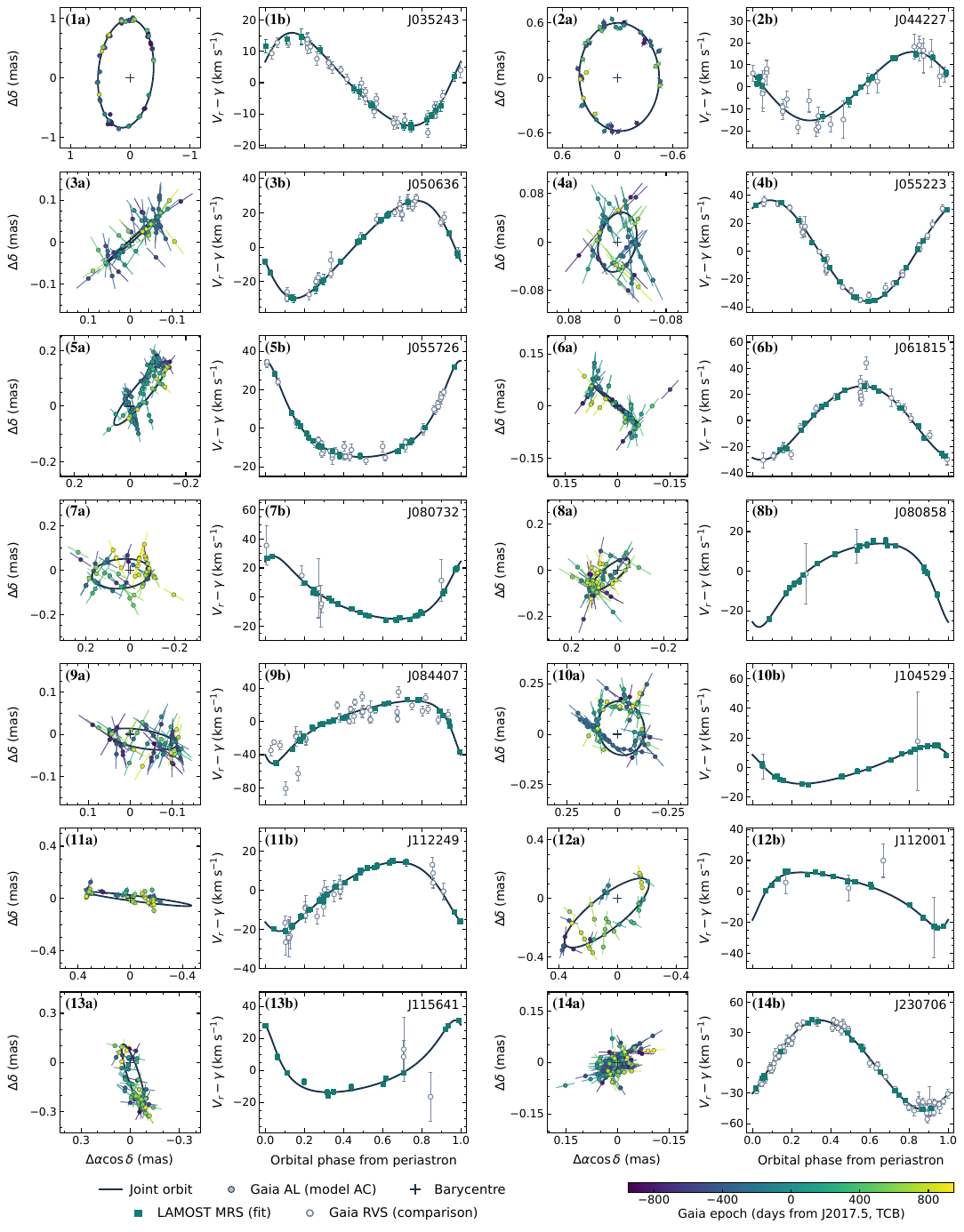}
    \caption{
    Joint orbital fits for the 14 Group C systems that pass the quality criteria.
    Panels (1a)--(14a) show the photocentric orbits, with each point combining a Gaia AL measurement and the model-predicted AC coordinate.
    Panels (1b)--(14b) show the phase-folded RVs relative to the respective velocity zero points.
    Gaia RVs are shown for comparison only.
    Error bars indicate formal $1\sigma$ uncertainties.
    }
    \label{fig:groupC_orbits}
\end{figure*}


\bibliographystyle{elsarticle-harv} 
\bibliography{example}






\end{document}